\documentclass[sigconf, nonacm]{acmart}
\usepackage{pvldb}

\renewcommand{\vldbdoi}{XX.XX/XXX.XX}
\renewcommand{\vldbavailabilityurl}{https://github.com/iDC-NEU/YiGraph}
\renewcommand{\vldbpagestyle}{empty}

\usepackage{balance}
\usepackage{bbding}
\usepackage{subcaption}
\usepackage{makecell}
\usepackage{multirow}

\usepackage{amssymb} 
\usepackage[linesnumbered,ruled,vlined]{algorithm2e}
\usepackage{pifont}
\usepackage{color}
\usepackage{xcolor}
\usepackage[shortlabels]{enumitem}
\usepackage{fontawesome}
\usepackage{xspace}

\usepackage{booktabs}
\usepackage{float}
\usepackage{amsmath}

\usepackage[capitalize]{cleveref}
\newcommand{\aref}[2]{\hyperref[#1]{\ref*{#1}{#2}}}

\usepackage{array}
\usepackage{tcolorbox}
\usepackage{wrapfig}
\usepackage{diagbox} 
\usepackage{enumerate} 
\usepackage{autobreak}
\usepackage{algpseudocode} 
\newtheorem{definition}{Definition}

\newcommand{\eat}[1]{}

\newcommand{\kw}[1]{{\ensuremath {\mathsf{#1}}}\xspace}
\newcommand{\system}{\kw{YiGraph\xspace}}

\newcommand{\Paragraph} [1] {\smallskip\noindent{\bf #1. }}

\newcommand{\rev}[1]{\textcolor{black}{#1}}
\newcommand{\newrev}[1]{\textcolor{black}{#1}}

\begin{document}

\title{YiGraph: Enabling Autonomous Graph Data Analysis with Algorithm-centric Agentic Workflow Construction}

\settopmatter{authorsperrow=5}
\newcommand{\YiGraphAffiliation}{%
  \affiliation{%
    \institution{Northeastern Uni.}
    \city{Shenyang}
    \country{China}
  }%
}

\author{Chaoyi Chen}
\YiGraphAffiliation
\email{chency6@\\mails.neu.edu.cn}

\author{Qiange Wang}
\YiGraphAffiliation
\email{wangqg@\\mail.neu.edu.cn}

\author{Zihan Wang}
\YiGraphAffiliation
\email{wangzh39@\\mails.neu.edu.cn}

\author{Jingqi Gao}
\YiGraphAffiliation
\email{gaoqj1@\\mails.neu.edu.cn}

\author{Hao Yuan}
\YiGraphAffiliation
\email{yuanh1@\\mails.neu.edu.cn}

\author{Xiaofei Gao}
\YiGraphAffiliation
\email{gaoxiaofei@\\mails.neu.edu.cn}

\author{Zhenbo Fu}
\YiGraphAffiliation
\email{fuzb@\\mails.neu.edu.cn}

\author{Peizheng Li}
\YiGraphAffiliation
\email{lipz2@\\mails.neu.edu.cn}

\author{Ge Yu}
\YiGraphAffiliation
\email{yuge@\\mail.neu.edu.cn}

\author{Yanfeng Zhang}
\YiGraphAffiliation
\email{zhangyf@\\mail.neu.edu.cn}




\begin{abstract}
Due to the semantic complexity of graph data and the diversity of graph analysis algorithms, non-expert users struggle to effectively translate high-level business requests into executable graph analysis workflows. In particular, solving real problems typically requires a multi-stage workflow involving multiple graph algorithms and graph queries. This hinders the broader adoption of graph analytics algorithms. To bridge the gap between end users and graph analytics techniques, we present \system, an agentic system for autonomous graph data analytics. \system employs the LLM as intelligent coordination hub and deterministic graph analytics algorithms as its core computational engine. Through an algorithm-centric unified orchestration framework, it bridges high-level intent and low-level execution, enabling automatic construction of multi-stage workflows over diverse graph algorithms, dependency-aware intermediate data transforming, and robust multi-step execution with effective failure recovery model. \rev{Experiments on both publicly available benchmarks and a complex problem benchmark derived from real-world business scenarios show that \system achieves accuracy comparable to human experts, reduces end-to-end deployment and execution overhead by 75.62\%--95.74\%, and improves accuracy by 0.33\%--86.00\% over representative agentic baselines.}
\end{abstract}

\maketitle



\vldbtopmatter
\section{Introduction}

\begin{figure}[t]
  \centering
  \includegraphics[width=\linewidth]{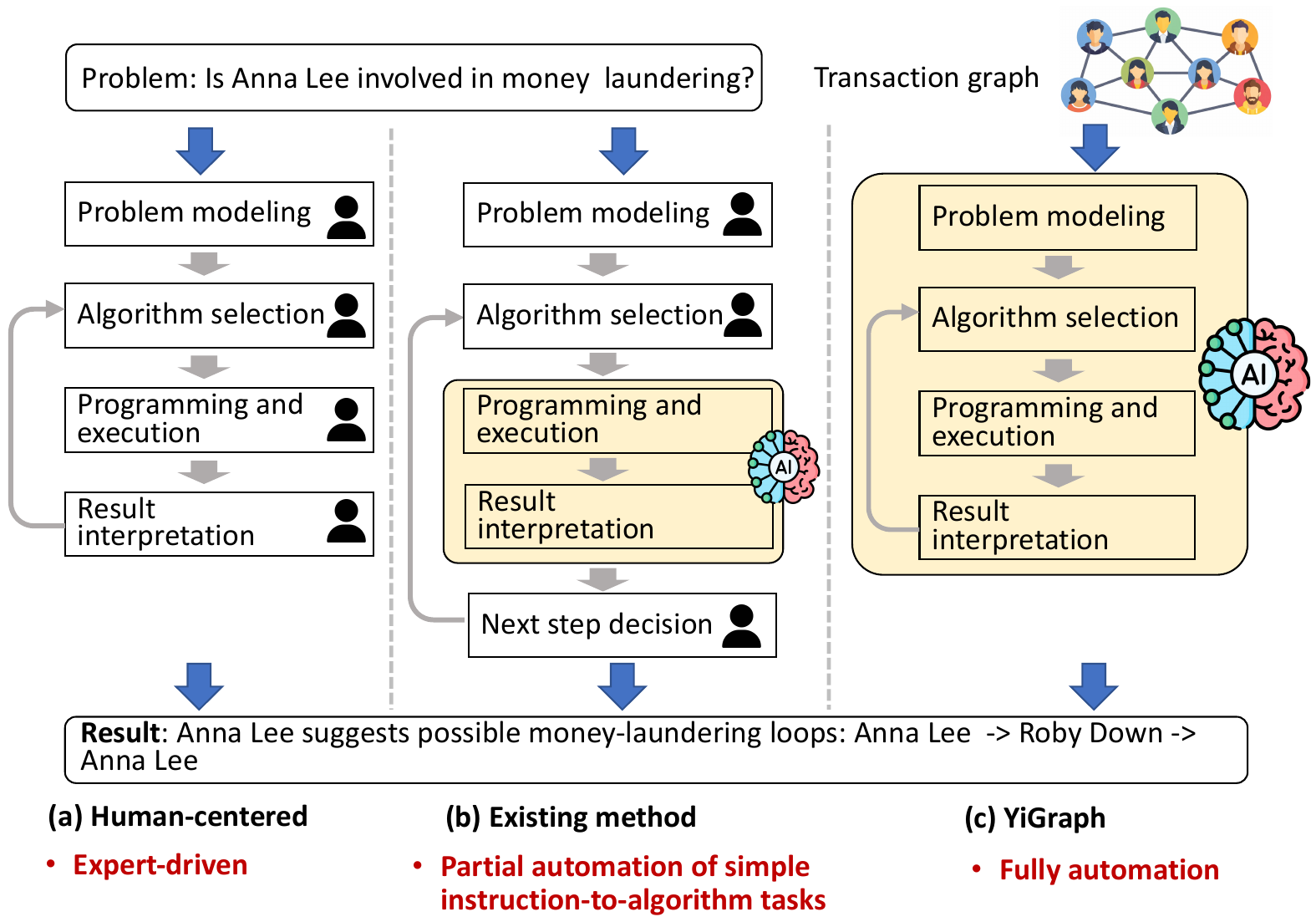}
  \vspace{-0.31in}
  \caption{Motivating autonomous graph analytics: Human-centered workflows, existing methods, and \system. 
  }
  \label{fig:sec1_motivate}
\end{figure}

Graph data analysis has a rich ecosystem of analytics, mining, and learning algorithms~\cite{gnn_survey_arxiv2019, GraphAnalysisSurvey_CSUR_2025, GSM_SIGMOD_2024}, yet remains challenging for non-experts due to complex graph semantics, algorithm diversity, and application-specific workflows.  For example, in Figure~\ref{fig:sec1_motivate}(a), investigating money laundering over large-scale transaction graphs typically requires a multi-stage workflow. Starting from a high-level investigative goal, analysts must iteratively model the problem, select graph algorithms, execute the analysis, and interpret results. These tightly coupled stages require flexible exchange and reuse of intermediate results. This largely manual process relies heavily on expert knowledge, making it tedious and error-prone.

Recently, large language models (LLMs) have demonstrated strong capabilities in complex problem solving~\cite{ChatGPT, deepseek_arxiv24, Gemini_2023, LLAMA_2023}, motivating growing interest in \textbf{agentic graph analytics}~\cite{LLMforGraphSurvey_SIGKDD_2024, GraphAgentSurvey_arxiv_2025}. 
One line of work~\cite{NLGraph_NeurIPS_2023, GraphInstruct_arxiv_2024, TalklikeaGraph_iclr_2024, LLM4DyG_KDD_2024, GPT4Graph_arxiv_2023, GraphWiz_kdd_2024, ProGraph_NeurIPS_2024, GraphAgent_emnlp_2025} relies on LLMs solely to solve specific graph problems. However, these methods cannot achieve accurate data analysis due to the limitations of LLMs in precise computation. 
Another line of work~\cite{GCoder_arxiv_2024, GraphToolFormer_arxiv_2023, GraphToolInstruction_SIGKDD_2025, MAGTS_arxiv_2025, GraphAgentReasoner_arxiv_2024, GraphTeam_arxiv_2024, chat2graph} integrates LLMs with external graph libraries~\cite{networkx_python_2008, PyG_arXiv_2019} to combine reasoning with accurate computation. However, these methods do not support fully autonomous, end-to-end graph analysis. They are limited to partially automating simple \textbf{instruction-to-algorithm} execution tasks (e.g., \emph{"computing node importance using PageRank"}, or \emph{"using GCN for node classification"}). In contrast, real-world tasks are typically expressed in natural language and require multi-stage problem solving (e.g., \emph{"identifying the three most important base stations, then finding a path that visits each exactly once, and \rev{determine which base station has the highest total traffic}"}). Existing methods still rely heavily on manual effort for workflow construction, with automation largely limited to the execution stage, as shown in Figure~\ref{fig:sec1_motivate}(b).

Fully autonomous graph analytics is inherently challenging, as it involves orchestrating multiple interdependent subtasks into a coherent workflow, where both task generation and execution are open-ended. Reliable automation in this setting requires handling both individual subtasks and cross-stage data dependencies and interactions. We observe that a promising way to address this challenge is to adopt an algorithm-centric orchestration paradigm. Instead of relying on unconstrained LLM-based code generation, this paradigm organizes the workflow around well-defined algorithmic components with explicit input–output interfaces, enabling more structured coordination across stages. 
Grounding decisions in algorithm selection and composition reduces open-ended generation to semantic search over a bounded space, improving the reliability of end-to-end graph analysis.
However, achieving this paradigm still requires addressing multiple key challenges. 

First, \textbf{there is no reliable mechanism to translate high-level analytical intent into executable algorithm workflows.} Users typically express \emph{what} to analyze rather than \emph{how} to perform it. Existing LLM-driven approaches generally rely on a simple instruction-to-algorithm mapping design, which can hardly bridge the gap between analytical intent and executable algorithms. Second, \textbf{LLMs struggle with reliable invocation and result processing for diverse graph algorithms.} Graph algorithms expose heterogeneous inputs, parameter semantics, and execution patterns, lacking a unified abstraction for reliable invocation~\cite{GraphScope_vldb_2021}. Meanwhile, their outputs are often large-scale and lack structured representations, making them difficult for LLMs to interpret and reason over under limited context budgets~\cite{MAGTS_arxiv_2025, GraphAgentReasoner_arxiv_2024}. Third, \textbf{complex inter-stage data dependencies hinder automated workflow execution.} In multi-stage tasks, upstream results often require transformation into graph views or representations compatible with downstream inputs. Existing methods largely rely on manual handling, limiting automation and scalability~\cite{chat2graph, GraphTeam_arxiv_2024}. Fourth, \textbf{error propagation makes robust analytical execution inherently difficult.} In a multi-stage execution workflow, errors can propagate across stages and affect the final results, making root causes non-isolated and hard to predict, leading to significant accuracy degradation in multi-stage workflows~\cite{GraphCogent_arxiv_2025}.

In this work, we present \system, a system specially designed for intelligent and autonomous graph data analytics, as shown in Figure~\ref{fig:sec1_motivate}(c). 
\rev{
\system inherits AAG\cite{AAG_arxiv_2026}'s algorithm-centric paradigm and hierarchical analytical knowledge organization, while introducing four key mechanisms to realize reliable autonomous analytics from user intent to multi-stage execution: \textit{(1) intent-to-DAG translation}, which progressively decomposes complex intents into executable algorithm workflows; \textit{(2) schema-guided interaction}, which constrains LLM--algorithm communication with explicit input/output contracts and filters raw outputs into task-relevant results; \textit{(3) inter-task dependency modeling and transformation}, which explicitly connects heterogeneous algorithms across stages and automatically adapts upstream outputs for downstream execution; and \textit{(4) dependency-aware failure localization and recovery}, which traces propagated errors to relevant upstream tasks and enables continued execution without restarting the entire workflow. Together, these mechanisms operationalize the AAG vision as an end-to-end system for reliable and efficient multi-stage graph analytics.}

\rev{
To the best of our knowledge, \system is the first system to standardize the execution process of graph analytics workflows. Unlike table analytics, where operators and composition rules are largely standardized, graph analytics faces two graph-specific challenges: selecting appropriate algorithms from a diverse algorithm space and composing heterogeneous algorithms across stages. \system addresses the first challenge by organizing the open algorithm space into a hierarchical knowledge base, narrowing algorithm search to the relevant task category rather than the entire space. It addresses the second by defining four inter-task dependency types based on algorithm I/O schemas, together with corresponding adaptation rules, enabling heterogeneous graph algorithms to be reliably composed into executable multi-stage DAG workflows.
}

We evaluate \system on basic instruction-to-algorithm tasks~\cite{NLGraph_NeurIPS_2023, GraphWiz_kdd_2024, GraphInstruct_arxiv_2024} and synthesized intent-driven multi-stage problems. On basic tasks, \system outperforms GraphTeam~\cite{GraphTeam_arxiv_2024} and Chat2Graph~\cite{chat2graph} by 0.33\%--86.00\% in accuracy. On intent-driven analytics, \system achieves accuracy comparable to human experts while reducing end-to-end deployment and execution overhead by 75.62\%--95.74\%. Against Chat2Graph, it improves analytical accuracy by 44\%--56\% and reduces end-to-end runtime by 19.91\%--56.35\%. 
\section{Related Work and Limitations}
\label{sec:background}

\begin{table*}[t]\footnotesize
  \centering
  \caption{ Comparison of our proposal with representative work on agentic graph data analytics.} 
  \vspace{-0.15in}
  \setlength{\tabcolsep}{4pt}
  \renewcommand{\arraystretch}{0.50}
  \begin{tabular}{llllllll}
    \toprule
    \textbf{Category}  & \textbf{Method} &  \textbf{Problem solving} & 
\makecell[l]{\textbf{Algorithm}\\\textbf{selection}} & 
\makecell[l]{\textbf{Algorithm}\\\textbf{invocation}} & 
\makecell[l]{\textbf{Graph data / }\\\textbf{Algorithm results}\\\textbf{to LLM}} 
& 
\textbf{Multi-stage} &  
\makecell[l]{\textbf{Error}\\\textbf{recovery}} \\
    \midrule
    \multirow{1}{*}{Pure-LLM} 
    & \makecell[l]{NLGraph~\cite{NLGraph_NeurIPS_2023}, GPT4Graph~\cite{GPT4Graph_arxiv_2023}, \\GraphWiz~\cite{GraphWiz_kdd_2024}, GraphInstruct~\cite{GraphInstruct_arxiv_2024},\\ LLM4DyG~\cite{LLM4DyG_KDD_2024}, Talk like a Graph~\cite{TalklikeaGraph_iclr_2024}} & Instruction-driven & N/A & N/A & \multirow{1}{*}{Graph data} & N/A & N/A\\
    \midrule
    \multirow{5}{*}{\makecell[l]{Agentic graph \\ data analysis}} 
    & \makecell[l]{MA-GTS~\cite{MAGTS_arxiv_2025},\\ Graph-ToolFormer~\cite{GraphToolFormer_arxiv_2023},\\GraphTool-Instruction~\cite{GraphToolInstruction_SIGKDD_2025}} & Instruction-driven & LLM &  \makecell[l]{External \\ graph library} & \multirow{5}{*}{\makecell[l]{+ Algorithm \\execution result}} & N/A & N/A  \\
                      & GraphAgent-Reasoner~\cite{GraphAgentReasoner_arxiv_2024} & Instruction-driven & N/A & GAS-like API &  & N/A & N/A  \\
                      & GCoder~\cite{GCoder_arxiv_2024} & Instruction-driven & LLM &  Code generation & & N/A & N/A  \\
                      & GraphTeam~\cite{GraphTeam_arxiv_2024}& Instruction-driven &  \makecell[l]{RAG with flat \\ algorithm knowledge} & Code generation &  & N/A & Local  \\
                      & Chat2Graph~\cite{chat2graph} & Instruction-driven & LLM & GQL & & N/A & N/A  \\
    \midrule
    & \system (Our proposal) & Intent-driven & \makecell[l]{RAG with hierarchical \\ algorithm knowledge} & \makecell[l]{\textcolor{black}{Algorithm-centric} \\ \textcolor{black}{MCP}}  & \makecell[l]{\textcolor{black}{Key subgraph}\\ \textcolor{black}{and necessary result}} & Yes & Global  \\
    \bottomrule
  \end{tabular}
  \vspace{-0.05in}
  \label{tab:sec2_comparison}
\end{table*}

\Paragraph{Graph Data Analysis} Graph data analysis generates results from a graph $G$ and a query $Q$ by computing over vertices, edges, and their topological relationships. It covers diverse tasks~\cite{floyd1962algorithm, hart1968formal, freeman1977set, brin1998anatomy, haveliwala2002topic, tarjan1972depth, seidman1983network, ullmann1976algorithm, yan2002gspan, GCN_ICLR_2017, GraphSage_NIPS_2017, GAT_ICLR_2018}. Applications such as fraud detection~\cite{akoglu2015graph, wang2019semi} combine these methods into heterogeneous workflows that challenge non-experts, motivating two directions: \textbf{Graph data analysis based on pure LLMs} and \textbf{agentic graph data analysis.}

\subsection{Graph Data Analysis Based on Pure LLMs}
Pure-LLM methods mainly follow two directions. One direction improves graph reasoning through prompting~\cite{NLGraph_NeurIPS_2023, GPT4Graph_arxiv_2023, LLM4DyG_KDD_2024, TalklikeaGraph_iclr_2024} or task-specific fine-tuning~\cite{GraphWiz_kdd_2024, GraphInstruct_arxiv_2024}, typically by serializing graph structures and instructions into text. The other studies graph foundation models~\cite{GraphGPT_SIGIR_2024, GraphAgent_emnlp_2025, GFMSurvey_arxiv_2025} that learn transferable graph representations or align graph and language spaces. However, these methods remain limited by the LLM context window and the difficulty of performing precise graph analytics through model-internal reasoning alone.

\subsection{Agentic Graph Data Analysis
}
Recent studies combine LLM reasoning with external graph systems for more accurate graph analysis~\cite{GraphToolFormer_arxiv_2023, GraphToolInstruction_SIGKDD_2025, GCoder_arxiv_2024, MAGTS_arxiv_2025, GraphAgentReasoner_arxiv_2024, GraphTeam_arxiv_2024, chat2graph}. MA-GTS~\cite{MAGTS_arxiv_2025} coordinates agents for problem understanding, graph modeling, algorithm matching, and code execution. GraphAgent-Reasoner~\cite{GraphAgentReasoner_arxiv_2024} adopts distributed execution, with each agent maintaining one graph node. GraphTeam~\cite{GraphTeam_arxiv_2024} coordinates agents for problem refinement, knowledge retrieval, and solution generation. Chat2Graph~\cite{chat2graph} translates natural-language questions into graph queries through LLM-graph database interaction.

Another line of work on LLM-based data agents primarily targets relational and tabular analytics~\cite{Andy_report_2024, jiang2025siriusbi, DataAgentSurvey_ARXIV_2025, sun2025agenticdata, zhang2025deepanalyzeagenticlargelanguage,li2025deepeye}. These methods are difficult to extend to graph analytics due to fundamental differences in both data structure and execution interfaces. On the one hand, graph data is inherently heterogeneous and encodes complex topological dependencies, making it challenging for LLMs to capture. On the other hand, graph analytics lacks a unified abstraction (e.g., SQL): graph queries, graph algorithms, and graph learning methods exhibit diverse inputs, parameter semantics, and execution patterns, hindering consistent understanding and invocation in a unified execution layer.

\subsection{Limitations}
Table~\ref{tab:sec2_comparison} summarizes recent research on the automation of graph data analysis, which primarily focuses on instruction-driven tasks where users specify the algorithms. 
In contrast, real-world graph analysis is typically intent-driven: users provide high-level goals, while algorithm selection and workflow organization must be handled by the system. This mismatch limits their ability to support autonomous multi-stage analytics. We summarize these limitations. 

\Paragraph{Lack of transforming high-level intent into algorithm workflows}
Existing work mainly targets instruction-level tasks (e.g., path existence, PageRank), where intent directly maps to algorithms and can be handled by LLMs or flat knowledge (Table~\ref{tab:sec2_comparison}). In contrast, real-world graph analytics is open-ended: users specify \emph{what} to analyze rather than \emph{how}, requiring task decomposition, algorithm matching, and workflow construction.

\Paragraph{Lack of unified invocation and effective result handling}
Existing methods rely on tool-specific interfaces, such as GAS APIs~\cite{GraphAgentReasoner_arxiv_2024}, GQL~\cite{chat2graph}, library calls~\cite{GraphToolFormer_arxiv_2023, GraphToolInstruction_SIGKDD_2025, MAGTS_arxiv_2025}, or code generation~\cite{GCoder_arxiv_2024,GraphTeam_arxiv_2024}. These describe how to invoke tools, but not algorithm semantics (inputs, outputs, and functionality), limiting reliable usage. Moreover, raw graph data and outputs are often large-scale, quickly exceeding LLM context budgets and hindering effective reasoning.

\Paragraph{Lack of support for multi-stage workflow execution}
Real-world graph analytics involves multiple algorithms with explicit dependencies and intermediate result passing. For example, fraud detection may apply centrality analysis on subgraphs identified by prior community detection. However, most existing methods support only single-stage tasks and rely on manual data transformation for multi-step workflows (Table~\ref{tab:sec2_comparison}).

\Paragraph{Lack of workflow-level error recovery}
Errors can accumulate across multi-stage workflows. Even with 80\% per-stage accuracy, a four-step workflow yields a failure rate of about 59\%, making execution unreliable. Existing methods lack workflow-level recovery, and prior work only supports local retry for individual tasks~\cite{GraphTeam_arxiv_2024}.

\begin{figure}[tp]
  \centering
  \includegraphics[width=0.8\linewidth]{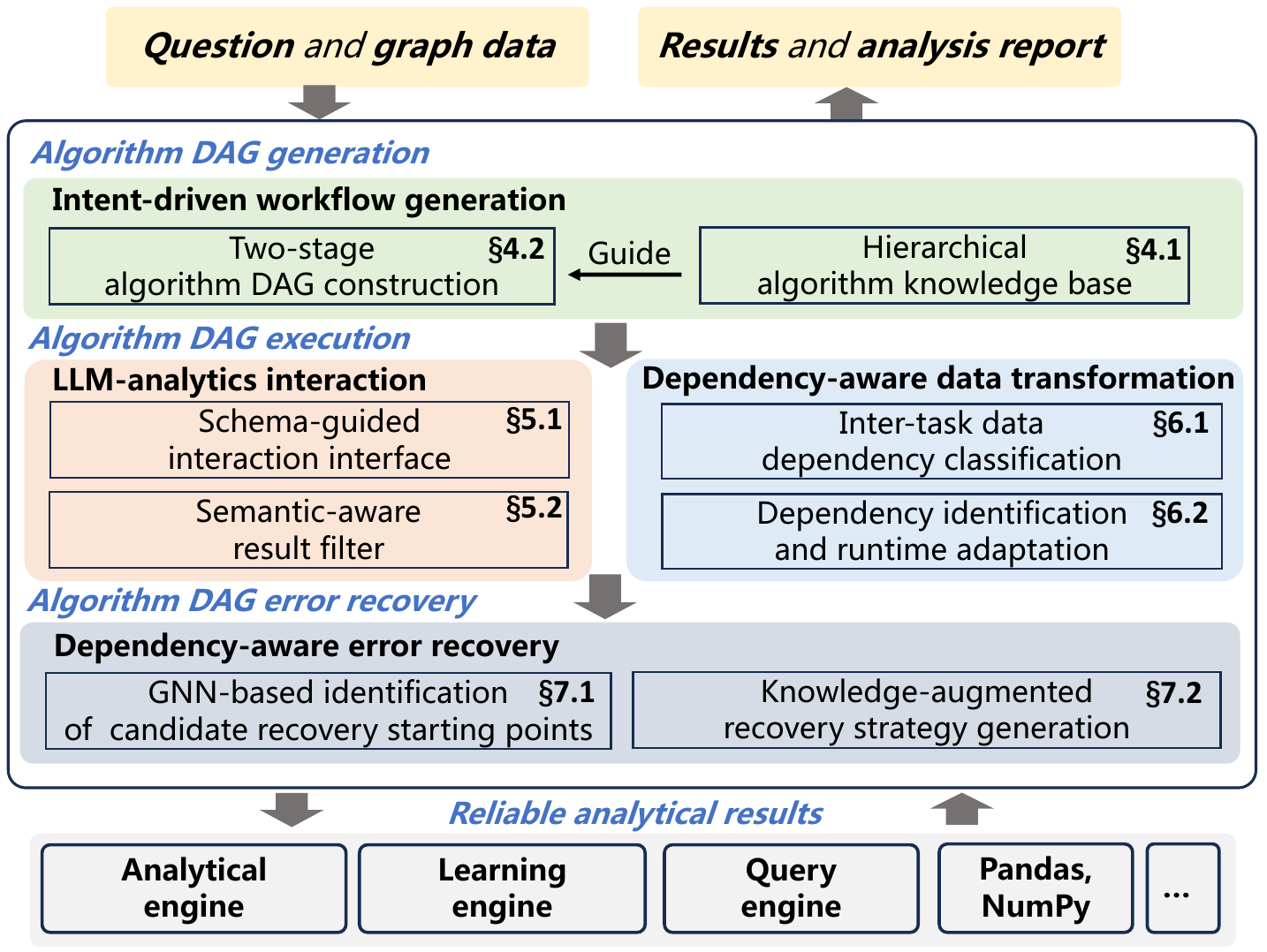}
  \vspace{-0.05in}
  \caption{\system overview.}
  \label{fig:sec3_system}
  \vspace{-0.2in}
\end{figure}

\section{\system Overview}
\label{system_overview}

To address these issues, we propose \system for end-to-end autonomous graph analytics, as shown in Figure \ref{fig:sec3_system}. Given a natural-language question and graph data, \system constructs and executes an algorithm-level DAG, and returns analytical results together with an interpretable report. The core design is algorithm-centric orchestration: LLMs coordinate intent understanding, planning, and explanation, while deterministic graph algorithms provide reliable computation. This turns open-ended graph analysis into structured selection, composition, and execution over a bounded algorithm space. To realize this design, \system integrates four coordinated components. First, intent-driven workflow generation uses the hierarchical algorithm knowledge base to decompose user intent and construct an executable algorithm DAG. Second, algorithm-centric LLM-analytics interaction provides a schema-guided interface for invoking diverse graph algorithms and extracting task-relevant results. Third, dependency-aware data transformation prepares downstream inputs by resolving graph-data and parameter dependencies across DAG nodes. Finally, dependency-aware error recovery uses the workflow topology and execution states to localize upstream error sources and perform targeted repair. 

\section{Intent-driven Workflow Generation 
}
\label{sec:knowledegbase}

To enable autonomous graph data analysis, a natural-language query must be translated into an executable multi-stage algorithmic workflow by identifying intents, decomposing them into sub-tasks, extracting dependencies, and organizing them into a computation DAG. However, this process is challenging because workflow construction relies on knowledge at different granularities, from task-level semantics for decomposition to algorithm-level semantics and execution constraints for selection.

To address this challenge, we adopt an external knowledge-driven, iterative approach that constructs workflows through top-down alignment. We first build a hierarchical knowledge base that organizes task categories, algorithm-level knowledge, and detailed execution constraints into multiple levels. On top of this, we then perform two-stage workflow construction. The first stage uses task-category knowledge to decompose user intent into sub-tasks solvable by known algorithm families and organizes them into a preliminary workflow. The second stage refines each sub-task using algorithm semantics and execution constraints to select suitable graph algorithms and construct the final executable workflow. This hierarchical process enables reliable translation from natural-language queries to executable graph analytics workflows.

\subsection{Hierarchical Algorithm Knowledge Base}
\label{subsec:hierarchicalKB}

\begin{figure}[t]
  \centering
  \includegraphics[width=0.8\linewidth]{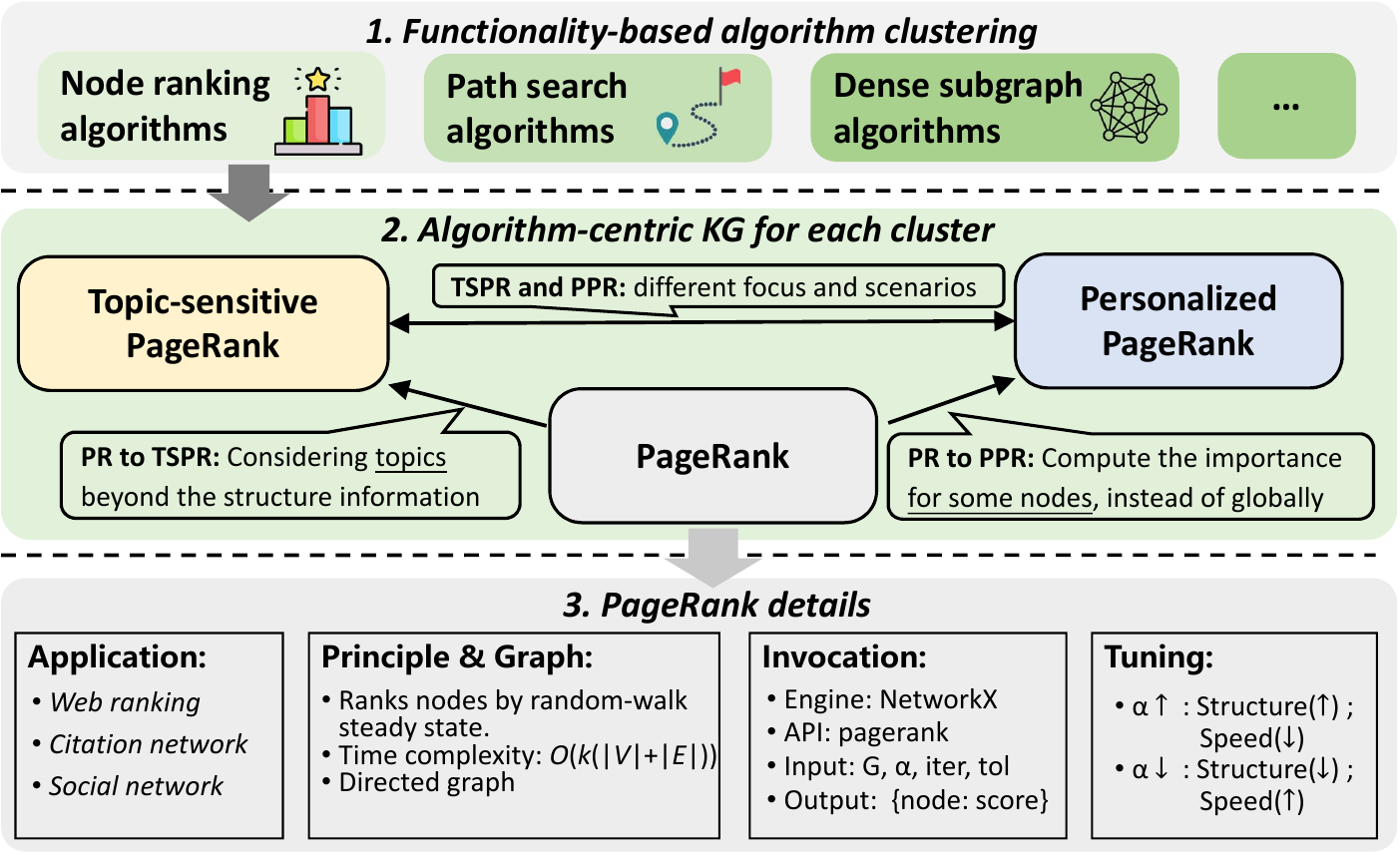}
  \vspace{-0.05in}
  \caption{Algorithm-centric hierarchical knowledge base.}
  \label{fig:sec4_kb_construction}
\end{figure}

Figure~\ref{fig:sec4_kb_construction} shows the architecture of hierarchical algorithm knowledge base. It is organized according to the semantic granularity required by different stages of the intent-to-algorithm mapping process. 

\rev{
The top task-category layer abstracts graph algorithms into atomic graph-analytics task classes, such as node ranking and path search. Each task class is characterized by its analytical intent and expected input/output schemas, connecting natural-language intents to executable algorithm families. Formally, we define each graph-analytics task class as $\mathcal{T}=\langle\mathcal{I},\mathcal{X},\mathcal{Y}\rangle$,
where $\mathcal{I}$ denotes the analytical intent, and $\mathcal{X}$ and $\mathcal{Y}$ denote the expected input and output, respectively. Each task class is associated with a set of executable algorithms $\mathcal{A}(\mathcal{T})$ whose input/output specifications conform to $\mathcal{X}$ and $\mathcal{Y}$. 
}
The middle algorithm-centric KG layer organizes concrete algorithms within each task category and connects them through semantic edges that capture their relationships and key functional distinctions such as variants, extensions, or alternative algorithms applicable under certain graph constraints. Traversing this KG enables structured candidate search from an initial algorithm to more suitable algorithms. The bottom algorithm-detail layer records execution-oriented knowledge, including I/O schemas, graph-type requirements, engine/API information, parameters, and complexity, which supports constraint validation and final algorithm selection. These three layers together enable progressive refinement from user intent to algorithm selection. 
\rev{Compared with MA-GTS~\cite{MAGTS_arxiv_2025}, which relies on LLM selection from candidate algorithm descriptions, YiGraph explicitly models inter-algorithm differences through semantic edges to guide algorithm selection.}

\Paragraph{Knowledge Base Construction}
We construct the hierarchical knowledge base through an automated, LLM-assisted pipeline. For each algorithm, the pipeline extracts execution-oriented usage knowledge from documentation, papers, and tutorials. It embeds application scenarios into a semantic space, builds a cosine-similarity $k$-nearest-neighbor graph, and applies Leiden community detection~\cite{Leiden_scientific_2019} to derive functionality-based task categories. The LLM then names each category and summarizes its action semantics and input/output schemas. Within each category, the pipeline compares algorithm-level knowledge to infer semantic relations and construct directed edges. The resulting knowledge base contains 21 task categories and 212 graph algorithms\footnote{\url{https://idc-neu.github.io/YiGraphDocs/en/docs/intro}.}, covering both traditional graph algorithms and graph learning methods. 
\rev{
The pipeline also supports incremental updates without full reconstruction. Given a new algorithm, it extracts usage knowledge and retrieves the closest task category via scenario embedding. If the algorithm is semantically compatible with the category and its input/output schemas match, it is assigned to that category and local semantic edges are inferred by comparison with algorithms in the same category. Otherwise, a new task category is created from its scenario and input/output schemas,  with the algorithm registered under the new category.
}

\begin{algorithm}[t]
\footnotesize
\SetAlgoNoLine
\SetAlgoNoEnd
\caption{Two-Stage Algorithm DAG Construction}
\label{alg:dag_construction}
\KwIn{User question $q$; hierarchical algorithm knowledge base $KB$}
\KwOut{Algorithm DAG $G_A=(V_A,E_A)$}

\SetKwFunction{Decompose}{Decompose}
\SetKwFunction{IsMultiTask}{IsMultiTask}
\SetKwFunction{SemanticSplit}{SemanticSplit}
\SetKwFunction{ExtractIntentIO}{ExtractIntentIO}
\SetKwFunction{MatchTaskCategory}{MatchTaskCategory}
\SetKwFunction{GetTaskOps}{GetTaskOps}
\SetKwFunction{FindInputSources}{FindInputSources}
\SetKwFunction{CreateIntentNode}{CreateIntentNode}
\SetKwFunction{BuildEdge}{BuildEdge}
\SetKwFunction{TaskSplit}{TaskSplit}
\SetKwFunction{GetTaskTypeOp}{GetTaskTypeOp}
\SetKwFunction{GetAlgGraph}{GetAlgGraph}
\SetKwFunction{SelectAlgorithm}{SelectAlgorithm}
\SetKwFunction{AppendAlgorithm}{AppendAlgorithm}
\SetKwFunction{InputAwareSplit}{InputAwareSplit}

\SetKwProg{Fn}{Function}{:}{}

\Fn{\Decompose{$q$}}{
    \uIf{\IsMultiTask$(q)$}{
        $(q_l,q_r) \leftarrow \SemanticSplit(q)$
        \tcp*{\textcolor{gray}{take the first task as $q_l$ according to semantic dependency}}
        \Decompose{$q_l$}\\
        \Decompose{$q_r$}\\
    }
    \Else{
        $(intent,in,out) \leftarrow \ExtractIntentIO(q)$\\
        $\mathcal{S}_{in} \leftarrow \FindInputSources(in,\mathcal{V}_I)$\\
        \uIf{$\mathcal{S}_{in} \neq \emptyset$}{
            $t \leftarrow \MatchTaskCategory((intent,in,out),\mathcal{T})$\\
            $v \leftarrow \CreateIntentNode((intent,in,out),t)$\\
            $V_I \leftarrow V_I \cup \{v\}$;
            $E_I \leftarrow E_I \cup \BuildEdge(\mathcal{S}_{in},v)$\\
        }
        \Else{
            $(q_{\text{in}},q_{\text{tar}})
            \leftarrow \InputAwareSplit(q,in)$
            \tcp*{\textcolor{gray}{construct missing input before solving the target}}
            $t_{\text{in}} \leftarrow
            \MatchTaskCategory(q_{\text{in}},\mathcal{T})$\\
            $v_{\text{in}} \leftarrow
            \CreateIntentNode(q_{\text{in}},t_{\text{in}})$\\
            $t_{\text{tar}} \leftarrow
            \MatchTaskCategory(q_{\text{tar}},\mathcal{T})$\\
            $v_{\text{tar}} \leftarrow
            \CreateIntentNode(q_{\text{tar}},t_{\text{tar}})$\\
            $\mathcal{V}_I \leftarrow
            \mathcal{V}_I \cup \{v_{\text{in}},v_{\text{tar}}\}$\\
            $\mathcal{E}_I \leftarrow
            \mathcal{E}_I \cup
            \BuildEdge(v_{\text{in}},v_{\text{tar}})$\\
        }
    }
}

\tcp{\textcolor{gray}{Stage 1: Task-category-guided question decomposition}}
$V_I \leftarrow \emptyset$;
$E_I \leftarrow \emptyset$;
$\mathcal{T} \leftarrow KB.\GetTaskOps()$\\
\Decompose{$q$}\\

\tcp{\textcolor{gray}{Stage 2: Constraint-aware algorithm selection}}
$V_A \leftarrow V_I$; $E_A \leftarrow E_I$\\
\ForEach{$v \in V_I$}{
    $G \leftarrow KB.\GetAlgGraph(v.t)$\\
    $alg \leftarrow \SelectAlgorithm(G,v)$\\
    $v.alg \leftarrow alg$\\
}
\Return{$G_A=(V_A,E_A)$}
\end{algorithm}

\subsection{Two-stage Algorithm DAG Construction}
\label{subsec:dag_construction}
We model an algorithm workflow as a DAG $G_A=(V_A,E_A)$ for reliable scheduling, where each node represents a sub-problem with its corresponding graph algorithm, and each edge captures inter-stage data or parameter dependencies. As shown in Algorithm~\ref{alg:dag_construction}, DAG construction proceeds in two stages. The first stage constructs an intermediate DAG over the task-category knowledge layer, mapping each sub-problem to a task category. The second stage refines each node using the matched algorithm KG and algorithm-detail layer to select a semantically suitable and executable algorithm, producing the final algorithm DAG.

\begin{figure}[t]
  \centering
  \includegraphics[width=\linewidth]{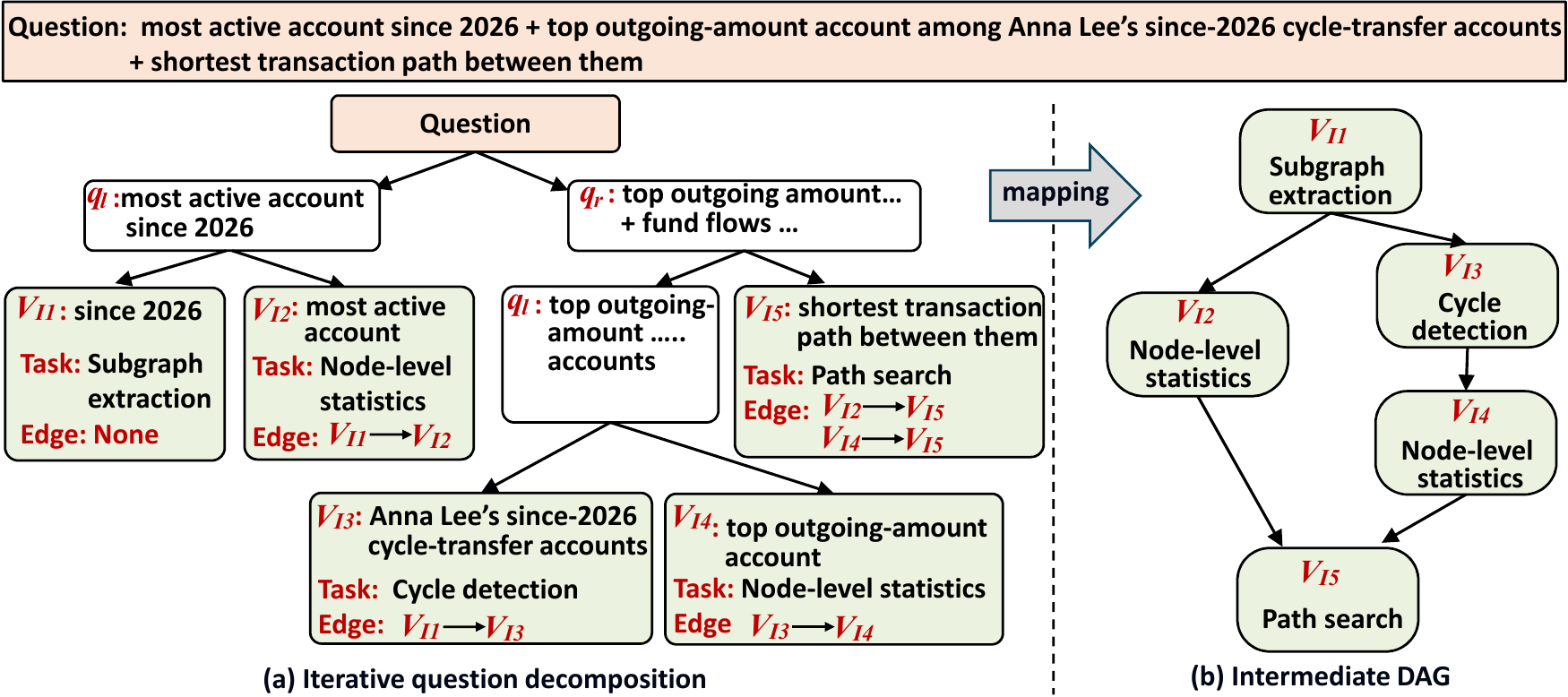}
  \vspace{-0.10in}
  \caption{Iterative problem decomposition using high-level task knowledge.}
  \label{fig:sec4_query_decompose}
\end{figure}

\paragraph{Stage 1: Task-category-guided question decomposition.}
\system iteratively decomposes the query based on its semantic execution order, or the original query order when no explicit dependency is identified, prioritizing the earliest subproblem until it can be matched to a graph task category. This preserves contextual constraints and allows later subproblems to reuse outputs from previously constructed nodes. As shown in Algorithm~\ref{alg:dag_construction}, \system splits a multi-task segment into the first subproblem $q_l$ and the remaining requirement $q_r$ (Lines 2--5). For a single-task segment, it extracts the intent and expected I/O and checks whether the required input is available from existing nodes (Lines 6--8). If so, the subproblem is matched to a task category and linked to its input sources (Lines 9--12); otherwise, it is further decomposed into an input-construction problem $q_{in}$ and a target-operation problem $q_{tar}$, with a dependency edge added between them (Lines 13--20). The process terminates when all leaf subproblems are matched to task categories with available inputs, producing the intermediate DAG in Figure~\ref{fig:sec4_query_decompose}(b).

\begin{figure}[t]
\vspace{-0.15in}
  \centering
  \includegraphics[width=0.77\linewidth]{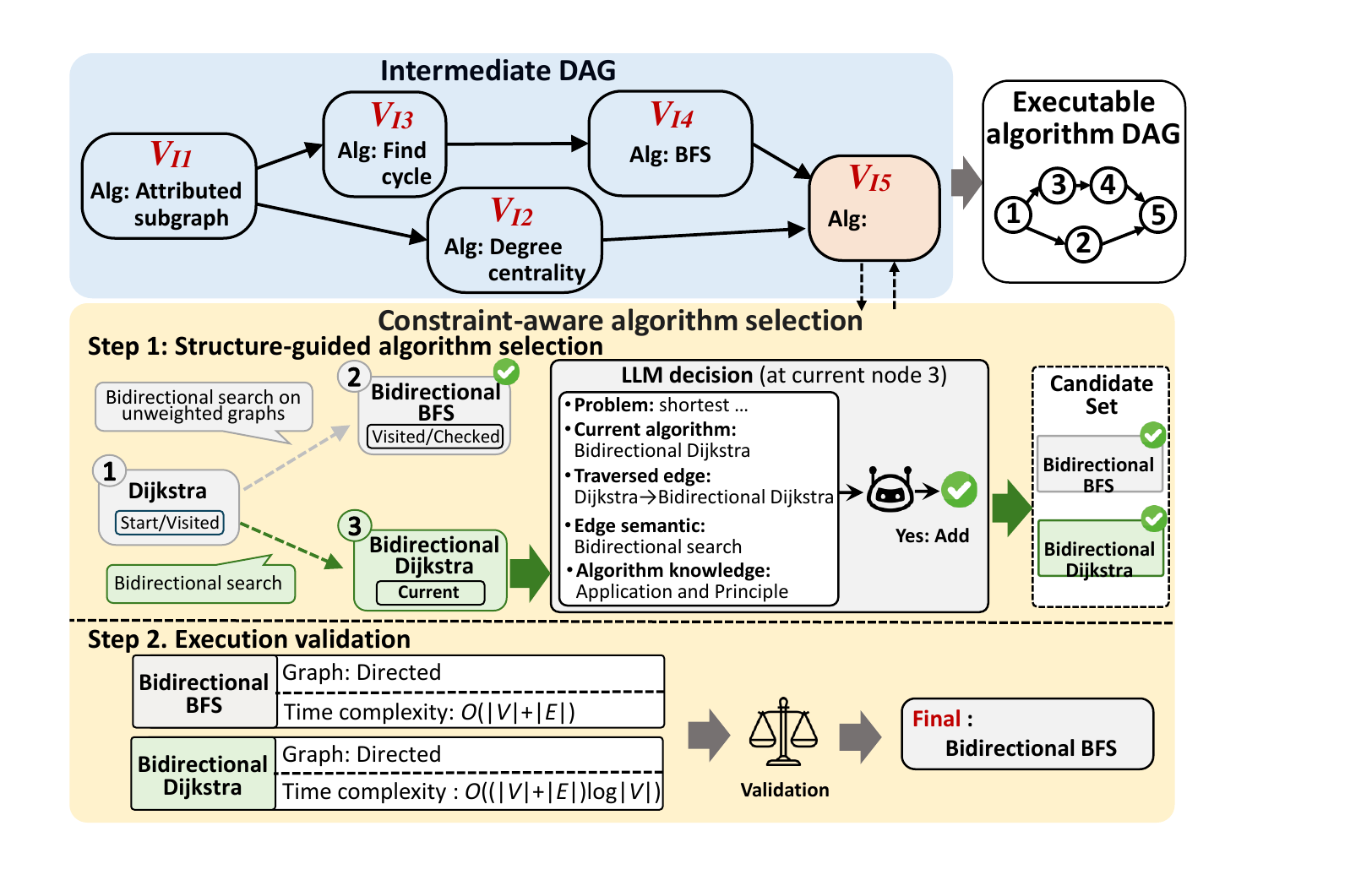}
  \vspace{-0.1in}
  \caption{\rev{Selecting the executable graph algorithm for $V_{I5}$ through semantic traversal and execution validation.}}
  \label{fig:sec4_dag_construction}
  \vspace{-0.1in}
\end{figure}

\vspace{-0.10in}
\paragraph{Stage 2: Constraint-aware algorithm selection.}
\rev{At this stage, YiGraph maps each task node to an executable graph algorithm. It first traverses the matched algorithm KG to guide candidate exploration through semantic edges between algorithms, avoiding exhaustive matching over all algorithms within the matched task category. Specifically, \system starts from the algorithm most semantically relevant to the current subproblem and performs DFS over the algorithm KG. Each edge captures a specific semantic relationship between two related algorithms and records their key functional distinction, such as specialization, extension, or alternatives under specific graph constraints. For each edge A→B, the LLM jointly evaluates the edge semantics and the functional knowledge of B against the current subproblem. If B is relevant and applicable, it is added to the candidate set and the traversal continues along its outgoing edges; otherwise, the branch is pruned and the traversal backtracks. After candidate exploration,} the algorithm-detail layer then filters these candidates by hard execution constraints, including input-graph type and graph-engine availability. Among the feasible candidates, \system selects the algorithm with the lowest estimated time complexity. Algorithm~\ref{alg:dag_construction} (Lines 23-27) summarizes this process. For each node, \system \rev{first retrieves candidate algorithms through the algorithm-centric KG (Line 25), then performs semantic matching and execution validation using the algorithm-detail layer (Lines 26-27).} \rev{Figure~\ref{fig:sec4_dag_construction} illustrates algorithm selection for the shortest-path node $V_{I5}$: KG traversal yields Bidirectional BFS and Bidirectional Dijkstra as candidates, and execution validation selects Bidirectional BFS due to its lower estimated time complexity.}

\rev{Given the registered task space $\mathbb{T}$, a question $q$ is supported if it can be decomposed into an executable task DAG in which each node maps to a registered task class with at least one executable algorithm and each dependency satisfies the corresponding input/output specifications. Thus, \system operates within a structured task space rather than freely generating arbitrary analytical procedures. Accordingly, \system provides reliable execution for queries that can be instantiated with algorithms registered in its knowledge base. When a required algorithm is unavailable, \system can fall back to LLM-based online code generation.}

\section{Algorithm-centric LLM-analytics Interaction}
\label{sec:llm_algorithm}

To address the invocation gap between LLM-based intent understanding and graph analytics execution, we present a unified execution layer mechanism for reliable algorithm invocation, semantic output interpretation, and task-aligned result filtering.

\subsection{Schema-guided Interaction Interface}
\label{subsec:schema_guided}
During each task node execution, the LLM needs to complete two key interactions with the graph algorithm: (i) \textbf{parameter configuration}, where it instantiates algorithm parameters according to the node semantics; and (ii) \textbf{output understanding}, where it interprets structured algorithm results for answer generation. However, the probabilistic and open-ended nature of LLMs conflicts with the deterministic constraints of graph algorithms, potentially leading to invalid parameters or incorrect output interpretation. To transform such fragile open-loop generation into a reliable and verifiable closed-loop process, we introduce a structured \textbf{schema} as an intermediate knowledge layer governing these interactions. The schema serves as a runtime contract for \textbf{closed-loop verification} and consists of two specifications:

\begin{itemize}[leftmargin=*]
  \item \texttt{InputSpec}: a set of parameter-level entries. For each parameter, we record 
  $\langle \texttt{name},\ \texttt{type},\ \texttt{constraint},\  \texttt{description},\ \texttt{required} \rangle$,
  where \texttt{type} specifies the data type, \texttt{constraint} captures value constraints (e.g., ranges/enumerations/defaults),
  \texttt{description} provides the semantic meaning of the parameter, and \texttt{required} indicates whether the parameter is mandatory.
  This specification guides the LLM to produce a verifiable invocation configuration.

  \item \texttt{OutputSpec}: an output-level entry. We record \\
  $\langle \texttt{name}, \texttt{type},\ \texttt{description} \rangle$,
  where \texttt{type} specifies the output's composite type (including container and element types), and \texttt{description} gives its semantics.
  It supports semantic interpretation and provides a deterministic basis for key-result filter.
\end{itemize}

\vspace{-0.1in}  
\subsection{Semantic-aware Result Filter}
\label{subsec:result_filter}

\begin{figure}[tp]
  \centering
  \includegraphics[width=0.85\linewidth]{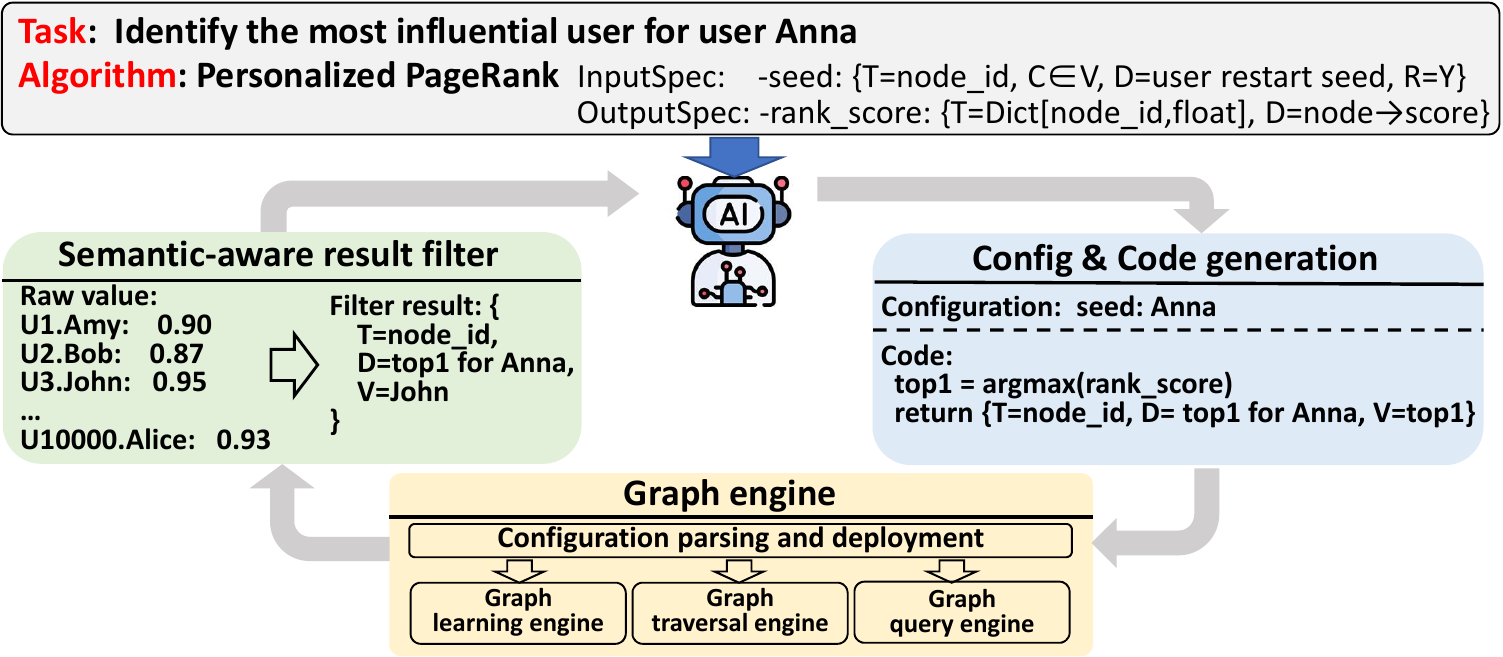}
  \vspace{-0.15in}
  \caption{Execution workflow for a single DAG node with schema-driven configuration and result filtering (T=type, C=constraint, D=description, R=required, V=value).}
  \label{fig:sec5_result_filter}
  \vspace{-0.2in}
\end{figure}

Graph algorithms may produce massive outputs that exceed the LLM context window. We therefore introduce a \textbf{semantic-aware result filter} that generates post-processing code and its schema to extract task-relevant results. As shown in Figure~\ref{fig:sec5_result_filter}, the LLM configures the algorithm from its \texttt{InputSpec} and generates filtering code based on the task semantics and algorithm \texttt{OutputSpec}. After execution, the raw output is filtered into compact key results: the values remain in the runtime state, while only the resulting \texttt{OutputSpec} is exposed to the LLM as compact semantic metadata. This allows the LLM to understand what result was produced and how it should be interpreted without accessing the full values, keeping context cost largely independent of graph and output size. The resulting semantic metadata also supports downstream dependency management and data transformation (Section~\ref{sec:datadep}).

\section{DEPENDENCY-Aware Data Transformation}
\label{sec:datadep}

In a multi-stage algorithm DAG, upstream outputs often require transformation into downstream inputs. This creates a key challenge: graph algorithms have heterogeneous input formats and parameter semantics, while upstream outputs are task-specific and often unstructured. Without explicit dependency modeling, orchestration relies on ad-hoc LLM reasoning or human intervention, making it error-prone and difficult to scale.

\begin{figure}[tp]
  \centering
  \includegraphics[width=\linewidth]{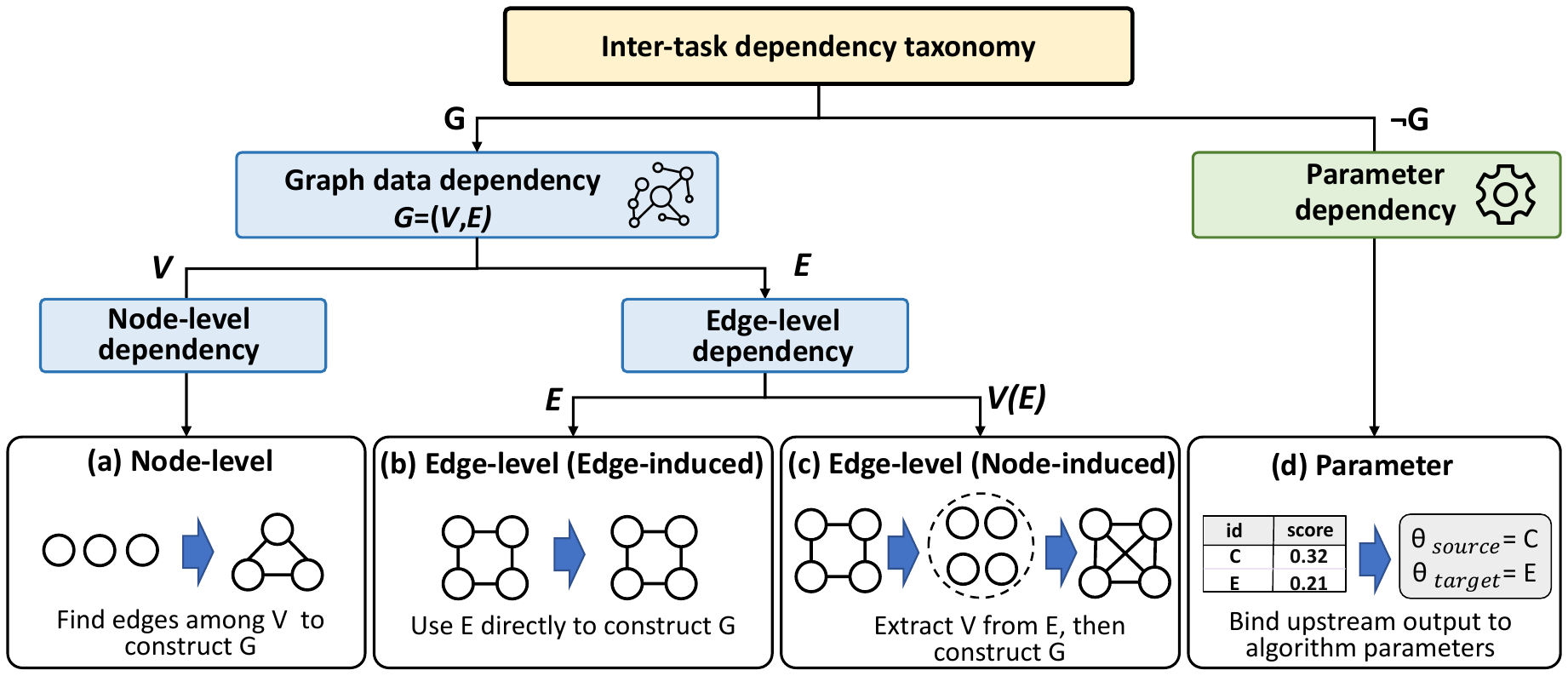}
  \vspace{-0.15in}
  \caption{\rev{Taxonomy and examples of inter-task dependencies in DAG execution. (a)–(c) Graph-data dependencies for downstream graph construction; (d) parameter dependency for downstream parameter binding.
  }}
  \label{fig:sec6_dag_type}
  \vspace{-0.2in}
\end{figure}

\subsection{Inter-task Data Dependency Classification}
\label{subsec:dep_identify}
To effectively automate this process, the key is to abstract diverse inter-task dependency handling into a finite set of dependency patterns that can be explicitly identified and reliably processed by the LLM. 
\rev{Since an inter-task dependency transforms upstream results into the inputs required by a downstream graph algorithm, we derive the dependency taxonomy from the algorithm’s input schema. In \system, the input schema of each algorithm consists of a graph object and a set of non-graph parameters, such as source, target, and threshold. Accordingly, we first classify inter-task dependencies into two types: graph data dependency and parameter dependency, as shown in Figure \ref{fig:sec6_dag_type}.}
This abstraction narrows the space of dependency reasoning from open-ended result interpretation to structured dependency resolution, enabling reliable data adaptation and parameter configuration during execution.

\Paragraph{Graph data dependency (GD)} 
The downstream task requires graph-structured input constructed from upstream results. 
\rev{Since a graph object is defined as $G=(V,E)$, its construction is  inherently driven by either a node set $V$ or an edge set $E$. To align upstream algorithm outputs with these two graph-construction modes, we classify the outputs used for downstream graph construction as either node-level results (e.g., selected nodes derived from node-ranking outputs) or edge-level results (e.g., paths returned by path-search algorithms). We therefore distinguish graph data dependencies into node-level dependency (NLD) and edge-level dependency (ELD).} 

\begin{itemize}[leftmargin=*]
    \item \textbf{Node-level dependency (NLD).} The upstream task outputs a node set, and the downstream task requires the induced subgraph over these nodes, as shown in Figure~\ref{fig:sec6_dag_type}(a).

    \item \textbf{Edge-level dependency (ELD).} The upstream task outputs an edge set. \rev{Since the edge set specifies both a set of edges and their incident nodes, the construction of the downstream graph can follow two different semantics: preserving the returned edges or using only their incident nodes. Therefore, ELD is further divided into edge-induced and node-induced dependencies.}

    \begin{itemize}[leftmargin=*]
        \item \textbf{$ELD^{EI}$ (Edge-induced).} Directly use the returned edges as the downstream graph input, as shown in Figure~\ref{fig:sec6_dag_type}(b).

        \item \textbf{$ELD^{NI}$ (Node-induced).} First derive involved nodes from returned edges, then extract all edges among them from the original graph, as shown in Figure~\ref{fig:sec6_dag_type}(c).
    \end{itemize}
\end{itemize}

\Paragraph{Parameter dependency (PD)} The upstream outputs determine downstream algorithm parameters rather than graph inputs. For example in Figure~\ref{fig:sec6_dag_type}(d), the source and target nodes come from an upstream filtering or ranking task.

\rev{The taxonomy is exhaustive under \system's input abstraction because it is hierarchically derived from the input schema of graph algorithms rather than from specific benchmark workflows. At the first level, each dependency targets either a graph input or a non-graph parameter. For graph inputs, the upstream results used for graph construction are further classified as either node-level or edge-level results; an edge-level result is then resolved either by preserving the returned edges or by reconstructing the graph from their incident nodes. }
\newrev{These categories also cover property graphs, which associate attributes with nodes and edges. Attributes passed with the graph are covered by graph data dependencies, while attribute values passed as non-graph inputs are covered by parameter dependencies.}
\rev{More complex workflow patterns, such as multiple predecessors or composite pipelines, can be decomposed into combinations of these four basic dependency types.}

\subsection{Dependency Identification and Adaptation}
\label{subsec:data_transformation}

\begin{algorithm}[t]
\footnotesize
\SetAlgoNoLine
\SetAlgoNoEnd
\caption{Inter-Task Dependency Identification and Data Adaptation (Per Node)}
\label{alg:dep_adapt}

\SetKwInOut{Input}{Input}
\SetKwInOut{Output}{Output}

\SetKwFunction{IdentifyDeps}{IdentifyDependencies}
\SetKwFunction{InferG}{InferGraphDepTypeAndLocateData}
\SetKwFunction{ResolveGraphDep}{ResolveGraphDep}
\SetKwFunction{ExtractParam}{ExtractParam}
\SetKwFunction{Union}{Union}
\SetKwFunction{ExtractSubGraph}{ExtractSubGraph}

\Input{Target task $u$($task$,$alg\_schema$); Predecessor tasks
$\mathcal{V}=\{v_1,v_2,\dots\}$; Global graph $G=(V,E)$.}
\Output{Adapted subgraph $G_u=(V_u,E_u)$; Task-specific parameters $\Theta_u$.}

$V_u \leftarrow \emptyset$;
$E_u \leftarrow \emptyset$;
$\Theta_u \leftarrow \emptyset$\\

\For{$v \in \mathcal{V}$}{
    \tcp{\textcolor{gray}{Phase 1: Extract graph-level dependencies}}
    $(GDep,PDep) \leftarrow
    \IdentifyDeps(u.task,u.alg\_schema,v.task)$\\

    \If{$GDep \neq \emptyset$}{
        $(gType,depData) \leftarrow
        \ResolveGraphDep(u.task,v.task,v.outputs)$
        \tcp*[f]{\textcolor{gray}{locate dependency data from runtime outputs}}\;

        $(V_v,E_v) \leftarrow
        \ExtractSubGraph(G,gType,depData)$\\

        $V_u \leftarrow V_u \cup V_v$;
        $E_u \leftarrow E_u \cup E_v$\\
    }

    \tcp{\textcolor{gray}{Phase 2: Extract parameter-level dependencies}}
    \If{$PDep \neq \emptyset$}{
        $\theta_v \leftarrow \ExtractParam(u,v)$;
        $\Theta_u \leftarrow \Theta_u \cup \theta_v$\\
    }
}

\If{$V_u=\emptyset \vee E_u=\emptyset$}{
    $V_u \leftarrow V$;
    $E_u \leftarrow E$\\
}

\Return{$G_u=(V_u,E_u),\Theta_u$}
\end{algorithm}

Based on the above taxonomy, we design an execution-aware adaptation module to prepare downstream inputs (Algorithm~\ref{alg:dep_adapt}). For each node, \system first identifies each incoming dependency as graph data or parameters. For \textbf{graph data dependencies}, \system extracts relevant upstream outputs and materializes the required graph structure through node-induced, edge-based, or hybrid reconstruction. For \textbf{parameter dependencies}, it generates handlers that map upstream results to downstream parameters and validates them against algorithm schemas. The adapted results are then assembled into engine-ready inputs for downstream execution. This structured dependency resolution enables reliable execution of multi-stage graph analytics.
\section{Dependency-Aware Error Recovery}
\label{recovery}

\begin{figure}[tp]
  \centering
\includegraphics[width=0.85\linewidth]{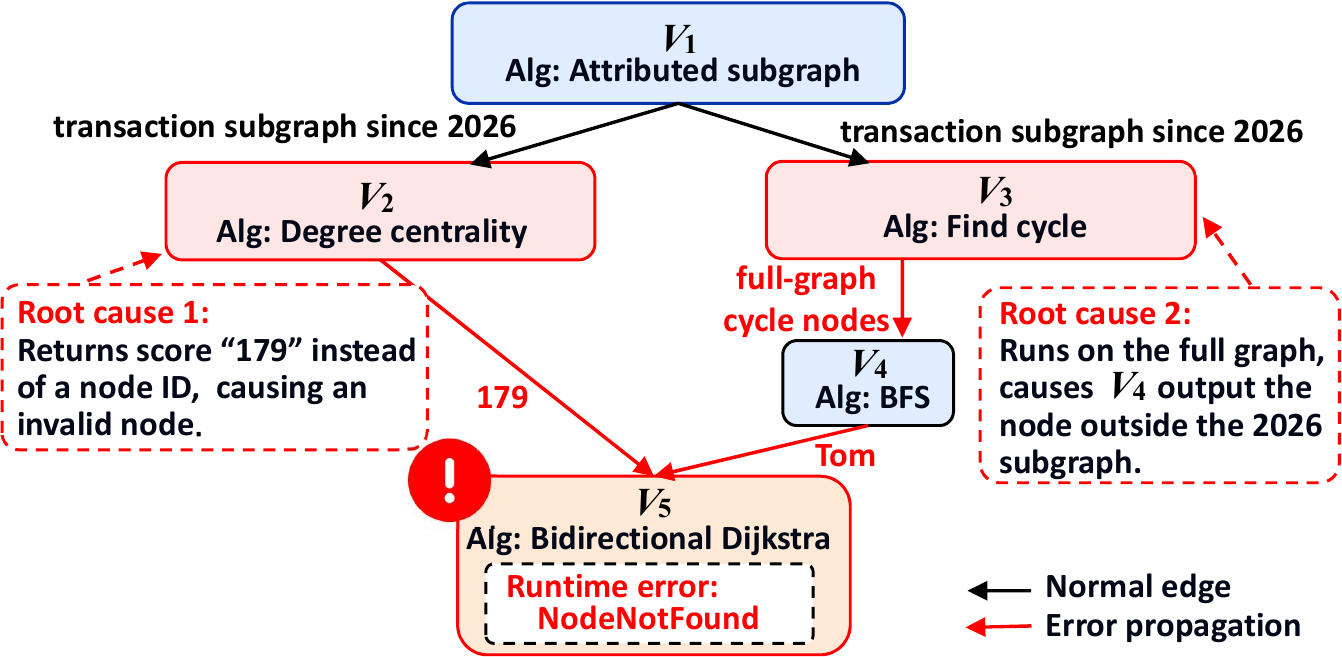}
  \vspace{-0.10in}
  \caption{The error at $V_{5}$ is jointly caused by \textcolor{black}{multiple upstream nodes{$V_{2}$ and $V_{3}$}}.}
  \label{fig:sec7_error_example}
  \vspace{-0.1in}
\end{figure}

During multi-stage graph analytics DAG execution, errors may arise from incorrect dependency resolution, misconfigured algorithm parameters, or faulty key-result filtering, causing execution failures or abnormal outputs that may propagate downstream. As illustrated in Figure~\ref{fig:sec7_error_example}, an error observed at the current node may originate from upstream nodes. Therefore, recovery faces two core challenges: identifying the true upstream error source and generating an effective repair strategy to re-execute from it.

\begin{definition}[Error Recovery]
Given an executable algorithm DAG $G_A=(V_A,E_A)$ and a failed node $f\in V_A$, let $G_f=(V_f,E_f)$ denote the subgraph containing $f$ and its upstream nodes. 
Error recovery identifies candidate recovery starting points $R_f\subseteq V_f$ and applies repair actions with re-execution from $R_f$ to eliminate the failure at $f$.
\end{definition}

The selection of $R_f$ affects both recovery effectiveness and overhead: too many candidates introduce unnecessary recovery attempts, while too few may miss the true error source. Our goal is therefore to identify candidate recovery starting points that can eliminate the current error with minimal cost. This requires jointly considering DAG dependencies, which capture error-propagation paths, and node attributes, such as task semantics, parameters, and execution states, which indicate potential error sources. Therefore, candidate recovery starting point identification can be naturally reduced to a node classification problem over attributed task DAGs. We observe that this task is well-suited to GNNs, as they can jointly model dependency topology and node attribute information for classifying whether a node is a recovery starting point.

\subsection{GNN-based Identification of Candidate Recovery Starting Points}
\rev{
Recovery-point localization is a structure-aware failure tracing problem on the task dependency graph, as errors may propagate across multiple dependencies and the observed failed node may not be the actual recovery starting point. While an LLM can reason over node semantics and error logs, it does not explicitly model such propagation through the graph structure. We therefore use R-GCN~\cite{RGCN_ESWC_2018} to encode the recovery subgraph, explicitly propagating information along dependencies while jointly capturing graph topology, node semantics, execution states, and error information.
}
Specifically, the recovery subgraph $G_f$ is a multi-relational graph whose nodes represent graph algorithm tasks and whose edges represent three dependency relations: graph-data, parameter, and logical dependencies. Since these relations have different semantics in information flow and error propagation, R-GCN applies relation-specific transformations while aggregating neighborhood information, enabling it to capture their distinct contributions to a failure. We further construct node features from task semantics and execution states and assign relation labels to dependency edges.

\Paragraph{Node Feature}
For each node in $V_f$, we build features from task-semantic and execution-state information. Task-semantic features describe the node's target task, including the associated subproblem and selected graph algorithm. Execution-state features capture runtime status, including success/failure signals, error messages, and the execution result of both the graph algorithm and filtering code. We encode  these fields with Sentence-BERT~\cite{SentenceBERT_EMNLP_2019}, and concatenate the embeddings into node feature:
 {
\begin{equation}
\mathbf{x}_v = [\mathbf{x}_v^{sem} ; \mathbf{x}_v^{state} ]
\end{equation}}
where $\mathbf{x}_v^{sem}$ and $\mathbf{x}_v^{state}$ denote the task-semantic feature and execution-state feature of node $v$, respectively.

\Paragraph{Edge Type}
Each edge in $E_f$ is labeled with one of three dependency relations: graph data, parameter, or logical dependency. These labels characterize inter-node dependency semantics and guide relation-specific message passing in R-GCN.

\Paragraph{Recovery Starting Point Prediction}
Given $G_f$ with node features and relation types, R-GCN produces a representation $\mathbf{h}_v$ for each node. Since the goal is to determine whether each node should be included in the candidate recovery set, we formulate recovery starting point identification as node-level binary classification. A single failure may require recovering multiple nodes jointly, so each sample may contain multiple positive nodes: 
{
\begin{equation}
p_v = \sigma(\mathrm{MLP}(\mathbf{h}_v))
\end{equation}
}
where $p_v$ is the probability that node $v$ is a recovery starting point. Nodes with $p_v > 0.5$ form the predicted recovery set. We train the model with binary cross-entropy loss: 
{
\begin{equation}
\mathcal{L} = - \sum_{v \in V_f} \left( y_v \log p_v + (1-y_v)\log(1-p_v) \right)
\end{equation}
}
where $y_v \in \{0,1\}$ is the ground-truth label: $y_v=1$ if node $v$ should be included in the candidate recovery set, and $y_v=0$ otherwise.

To train R-GCN, we construct a fault-recovery dataset of 1K workflows, including 700 failed and 300 successful cases. \rev{We synthesize only workflow structures and algorithm compositions, rather than failure behaviors or recovery labels.} Specifically, we randomly generate 100 DAG topologies with at most 10 nodes and 2--7 layers, assign graph algorithms and dependencies to each topology, and use an LLM to complete node-level semantics and verify workflow-level consistency. 
The resulting workflows are then executed in \system to obtain actual execution states, outputs, and error logs. For failed workflows, we identify recovery starting points by tracing upstream dependencies, correcting node configurations, and re-executing the workflow, with LLM assistance and human verification. 
\rev{Thus, the recovery labels are derived from execution-observed and verified failures rather than synthetically injected errors.}
\rev{This generation process exposes R-GCN to diverse DAG topologies, dependency structures, and algorithm compositions. For workloads with substantially different task semantics or workflow distributions, the same execution-and-verification process can be used to collect new failure traces and adapt the model. We split the dataset into training, validation, and test sets with a 70\%/20\%/10\% ratio.}

\subsection{Knowledge-Augmented Recovery Strategy Generation}

\begin{figure}[!t]
  \centering
  \includegraphics[width=\linewidth]{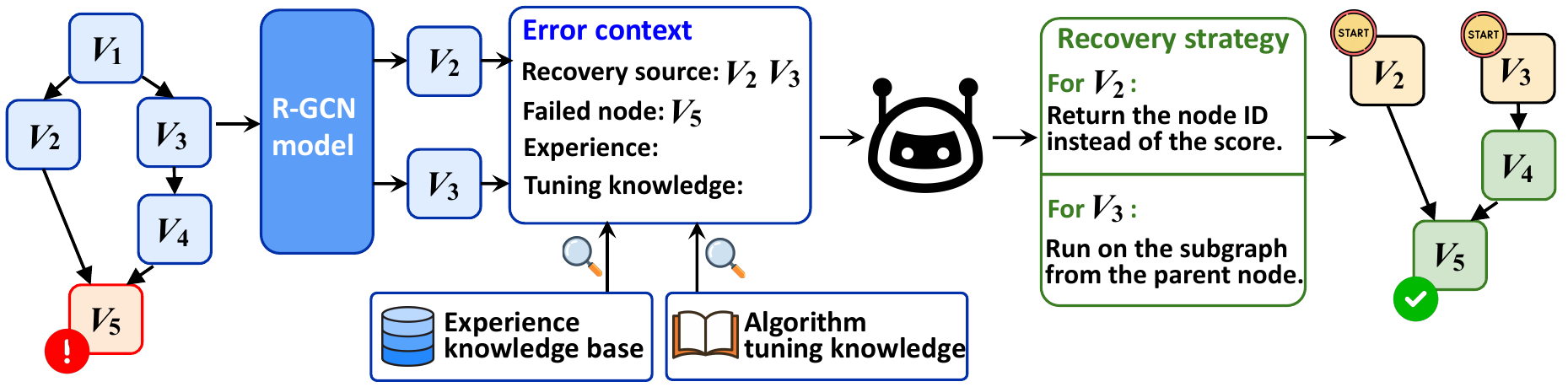}
  \vspace{-0.20in}
  \caption{Dependency-aware error recovery workflow.}
  \label{fig:sec7_recovery_overall}
\end{figure}

Repairing candidate recovery starting points involves large or open-ended action spaces for parameter tuning, dependency correction, and filtering-code repair, with limited guidance from error messages. 
We therefore design a knowledge-augmented recovery strategy generator that combines error context with two knowledge sources: historical repair experience for similar cases and graph algorithm tuning knowledge for parameter guidance.
As shown in Figure~\ref{fig:sec7_recovery_overall}, for each candidate node, \system combines the failed and candidate nodes' task semantics, execution states, and dependency path into an error context. It retrieves similar repairs from the experience knowledge base and algorithm-specific tuning guidance from the hierarchical knowledge base, enabling the LLM to generate a repair strategy. The workflow is then re-executed from the repaired node; if recovery fails, the new error context is used for the next retry until the retry limit is reached. Successful cases are stored for future retrieval. The initial experience knowledge base is built from the 700 failed workflows in the fault-recovery dataset. Each entry records the failed node, verified error-source nodes, their dependency paths, exception types, and successful repair strategies, together with node context including the subproblem, selected algorithm, error message, configuration, filtering code, and execution result.

\section{Evaluation}
\label{evaluation}

\label{experimental_setup}

\Paragraph{Environment} The platform uses two Intel Xeon Silver 4316 CPUs with 512 GB DRAM each and two NVIDIA RTX A6000 GPUs with 48 GB GDDR6 memory, running CUDA 12.4 on Ubuntu 20.04 LTS.

\begin{table}[t]
\centering
\footnotesize
\caption{Dataset description.}
\vspace{-0.15in}
\label{tab:Dataset}
\setlength{\tabcolsep}{3pt}
\renewcommand{\arraystretch}{1.15}
\resizebox{\linewidth}{!}{
\begin{tabular}{l l l l l}
\hline
\textbf{Type} &
\makecell[l]{\textbf{Business}\\\textbf{problems}} &
\makecell[l]{\textbf{Algorithmic}\\\textbf{categories}} &
\textbf{Graph data} &
\makecell[l]{\textbf{Graph size}\\\textbf{($|V|$, $|E|$)}} \\
\hline
Finance &
\makecell[l]{Anomaly\\detection} &
\makecell[l]{Path search /\\Cycle detection} &
AMLSim~\cite{AMLSim_2021} &
\makecell[l]{$|V|$: 1{,}000{,}000\\$|E|$: 18{,}175{,}128} \\

Social &
\makecell[l]{Influence\\analysis} &
\makecell[l]{Ranking /\\Community detection} &
TwitterSG~\cite{Twitter_2023} &
\makecell[l]{$|V|$: 753{,}944\\$|E|$: 12{,}848{,}093} \\

Protein &
\makecell[l]{Function\\prediction} &
\makecell[l]{Centrality analysis /\\Link prediction} &
ogbn-proteins~\cite{String_2023} &
\makecell[l]{$|V|$: 132{,}534\\$|E|$: 39{,}561{,}252} \\
\hline
\end{tabular}
}
\vspace{-0.18in}
\end{table}

\Paragraph{Problem and Dataset} 
We evaluate instruction-driven and intent-driven graph analysis problems. Instruction-driven problems have explicit objectives and are widely studied, whereas intent-driven problems require translating open-ended analytical goals into executable multi-step workflows, which is the focus of \system. For instruction-driven problems, we select six common tasks from three benchmarks: NLGraph~\cite{NLGraph_NeurIPS_2023}, GraphWiz~\cite{GraphWiz_kdd_2024}, and GraphInstruct~\cite{GraphInstruct_arxiv_2024}: Cycle Detection, Connectivity, Topological Sort, Shortest Path, Maximum Flow, and PageRank. We randomly sample 300 questions per task from these benchmarks, yielding 1,800 questions.
For intent-driven problems, \rev{since public benchmarks are scarce, we survey real-world analytics needs and construct problems accordingly.  
We consider three domains: finance, social networks, and protein analysis. For each domain, we select one representative dataset (Table~\ref{tab:Dataset}) and construct 25 problems in three steps.
(1)  We survey studies for common algorithms and datasets, and industry reports, white papers, and application cases for representative topics and analysis steps, selecting topics involving multiple graph subtasks.
(2) For each topic, the LLM receives the analysis steps, candidate algorithms, and dataset information to construct a DAG based on inter-step dependencies and generate a corresponding natural-language problem. The generated problem hides algorithm names while preserving sufficient task constraints to avoid ambiguous analytical objectives.
(3) We manually validate the consistency between the generated problems and their reference DAGs by reconstructing the workflow DAG from each problem, and retain only those problems for which the reconstructed DAG is consistent with the reference DAG, resulting in 25 problems per domain. The validated DAGs are then executed to obtain the ground-truth answers. Each validated DAG serves as the ground-truth DAG for report quality evaluation. 
We use GPT-5.4-mini with temperature 0 with identical instructions across domains.} 
The details of the three datasets are as follows:

\begin{itemize}[leftmargin=*]
\item \textbf{AMLSim}~\cite{AMLSim_2021} is a synthetic, agent-based dataset developed by IBM. It is designed to simulate banking transactions and provide ground-truth data for money laundering detection.

\item \textbf{TwitterSG}~\cite{Twitter_2023} is a signed, directed, edge-attributed Twitter user graph for social interaction and diffusion analysis.

\item \textbf{ogbn-proteins}~\cite{String_2023} is a protein-protein association network where nodes represent proteins and edges represent different types of biological interactions. It is widely used for functional module discovery and disease-related analysis.
\end{itemize}

\Paragraph{LLM backend}
For the foundation model, we select GPT-4o-mini(2024-07-18)~\cite{GPT4_2023} and Deepseek-V3~\cite{liu2024deepseek}, which respectively represent current closed-source models and open-source models.

\Paragraph{Baseline} In the end-to-end experiments, we compare \system with two representative graph agent systems: GraphTeam~\cite{GraphTeam_arxiv_2024} and Chat2Graph~\cite{chat2graph}, and 
\rev{two general LangGraph-based baselines, ReAct~\cite{React_arxiv_2022} and LLMCompiler~\cite{llmcompiler_arxiv_2023}. GraphTeam coordinates multiple specialized agents for problem solving, while Chat2Graph is a graph-native agent system supporting workflow-level planning and coordination. ReAct and LLMCompiler adopt a planner--code-agent architecture, where the planner decomposes queries and selects algorithms, and the code agent generates and executes code. ReAct alternates reasoning and action online, while LLMCompiler follows Plan-and-Execute to construct a task DAG with explicit dependencies. Execution failures trigger replanning, with up to four attempts for LLMCompiler and four iterations for ReAct, matching \system's retry setting. Both use algorithm documentation as the knowledge base, with the same algorithm coverage and graph tools as \system.}
\rev{For intent-driven problems, we invite nine graph-computing Ph.D. students solely as human-expert baselines, with three per domain independently solving all 25 problems. They are blinded to system outputs, ground truth, and other experts' responses. We report the average accuracy of the three experts per domain.}

\Paragraph{Metric} \rev{We report answer accuracy for both instruction-driven and intent-driven problems. An answer is correct only if it exactly matches the ground truth, and answer accuracy is the percentage of correctly answered questions. For intent-driven problems, we additionally report end-to-end time from receiving a question to generating the final report, and report quality.}
\rev{Report quality is evaluated on anonymized reports against ground-truth DAGs using a rubric-guided GPT-5.4-mini judge, rather than by subjective quality scoring. Structural completeness, logical coherence, and interpretability measure analysis-step coverage, dependency correctness, and result-supported conclusions, respectively. Each item is scored binary (0/1), and each metric is calculated as the percentage of correctly satisfied items. We use a fixed prompt with temperature 0 and average three independent evaluations for consistency.}

\begin{table}[t]
\centering \footnotesize
\setlength{\tabcolsep}{2.1pt}
\caption{Accuracy comparison among YiGraph, GraphTeam (GT), and Chat2Graph (C2G) on instruction-driven problems.}

\vspace{-0.1in}
\label{tab:instruction_accuracy}
\renewcommand{\arraystretch}{0.50}
\begin{tabular}{lrrrrrrr}
\toprule
\multirow{3}{*}{Task} & \multicolumn{3}{c}{GPT-4o-mini} & \multicolumn{3}{c}{DeepSeek-V3} \\
\cmidrule(lr){2-4} \cmidrule(lr){5-7}
 & GT & C2G & YiGraph & GT & C2G & YiGraph \\
\midrule
Cycle detection  
& 99.33\% & 10.00\% & \textbf{99.67\%}\textcolor{black}{\scriptsize $\uparrow$0.34\%} 
& 99.00\% & 50.00\% & \textbf{99.67\%}\textcolor{black}{\scriptsize $\uparrow$0.67\%} \\

Connectivity     
& 94.00\% & 9.33\% & \textbf{99.00\%}\textcolor{black}{\scriptsize $\uparrow$5.00\%} 
& 99.33\% & 46.67\% & \textbf{99.67\%}\textcolor{black}{\scriptsize $\uparrow$0.34\%} \\

Topological sort 
& 95.00\% & 13.33\% & \textbf{97.00\%}\textcolor{black}{\scriptsize $\uparrow$2.00\%} 
& 77.33\% &36.67\% & \textbf{99.00\%}\textcolor{black}{\scriptsize $\uparrow$21.67\%} \\

Shortest path    
& 95.67\% & 6.67\% & \textbf{99.00\%}\textcolor{black}{\scriptsize $\uparrow$3.33\%} 
& 97.67\% &60.00\%  & \textbf{99.33\%}\textcolor{black}{\scriptsize $\uparrow$1.66\%} \\

Maximum flow     
& 98.67\% & 3.33\%  & \textbf{99.33\%}\textcolor{black}{\scriptsize $\uparrow$0.66\%} 
& 99.00\% & 60.00\%& \textbf{99.33\%}\textcolor{black}{\scriptsize $\uparrow$0.33\%} \\

PageRank         
& 13.33\% & 10.00\%  & \textbf{99.33\%}\textcolor{black}{\scriptsize $\uparrow$86.00\%} 
& 16.00\% &46.67\% & \textbf{99.00\%}\textcolor{black}{\scriptsize $\uparrow$52.33\%} \\
\bottomrule
\end{tabular}
\vspace{-0.1in}
\end{table}

\begin{figure}[t]
    \centering
    \includegraphics[width=0.95\linewidth]{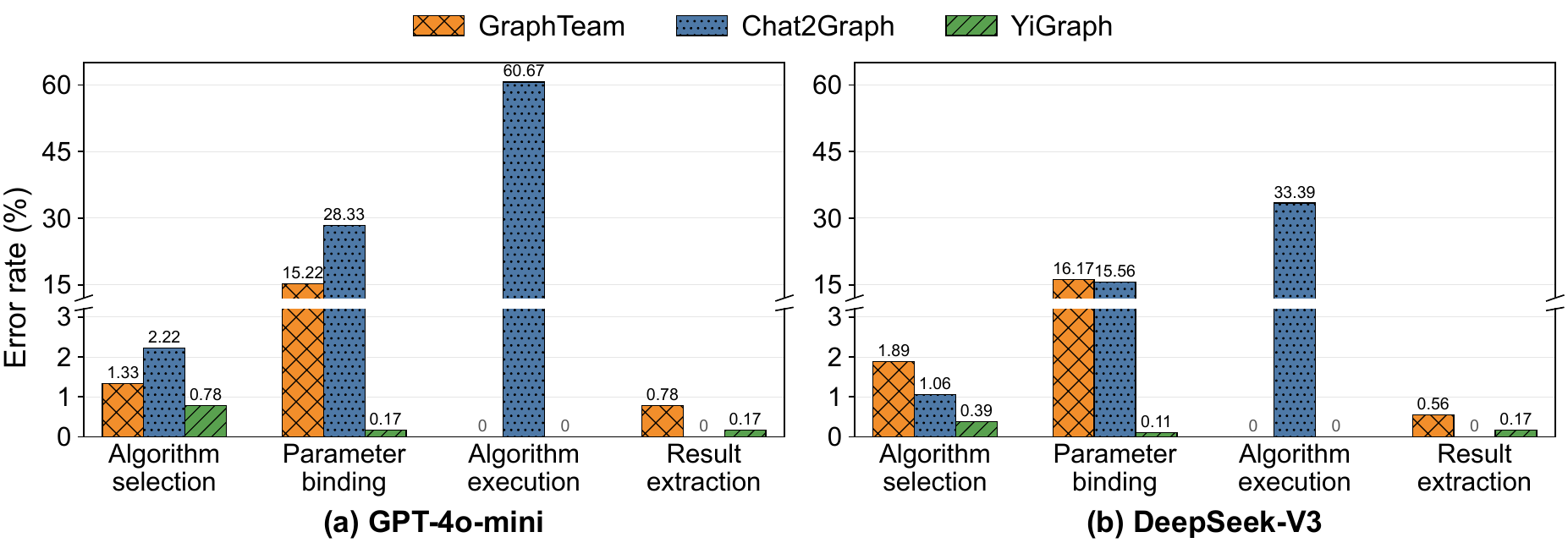}
     \vspace{-0.05in}
    \caption{\rev{Error ratio across four execution stages on instruction-driven problems.}}
    \label{fig:instruction_error_rates_broken}
    \vspace{-0.15in} 
\end{figure}

\subsection{End-to-End Performance Comparison}

\begin{figure*}[t]
  \centering
  \includegraphics[width=\textwidth]{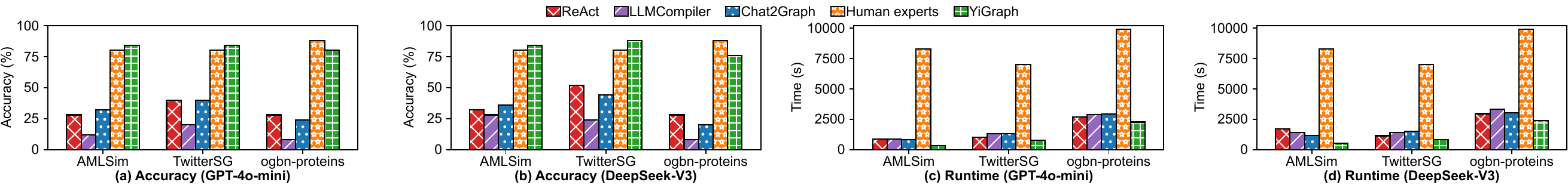}
  \vspace{-0.05in}
  \caption{\rev{Accuracy and runtime comparison of \system and baselines on intent-driven problems across three domains.}}
  \label{fig:sec8_intent_e2e}
  \vspace{-0.1in}
\end{figure*}

\begin{figure*}[t]
  \centering
  \begin{minipage}[t]{0.49\textwidth}
    \centering
    \includegraphics[width=\linewidth]{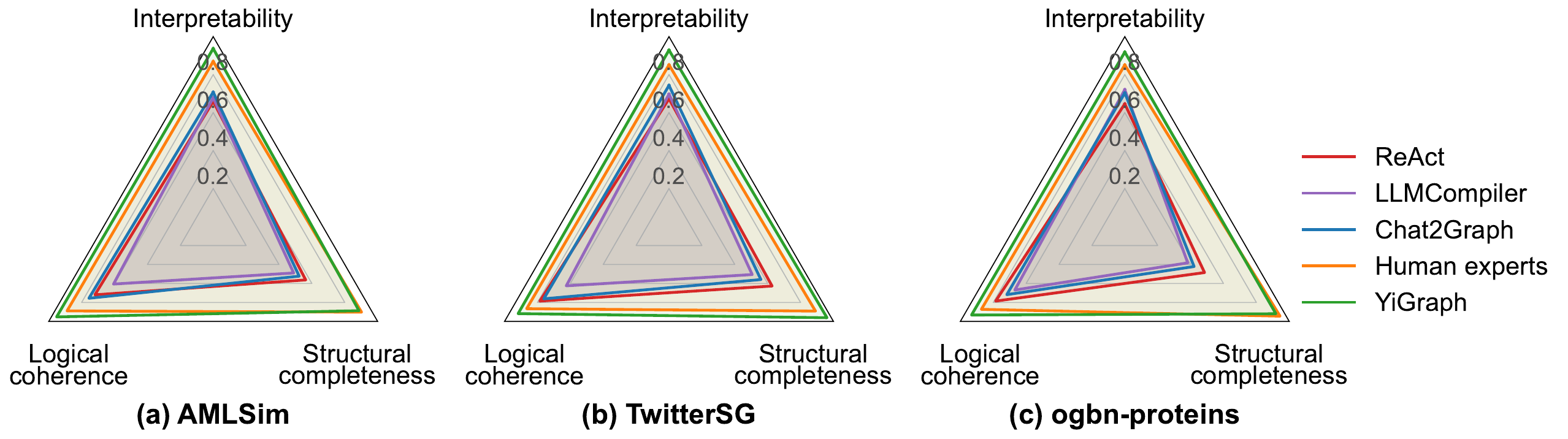}
    \vspace{-0.20in}
    \caption{\rev{Report quality of \system and baselines under GPT-4o-mini.}}
    \label{fig:sec7_intent_report_quality_gpt4o_mini}
  \end{minipage}
  \hfill
  \begin{minipage}[t]{0.49\textwidth}
    \centering
    \includegraphics[width=\linewidth]{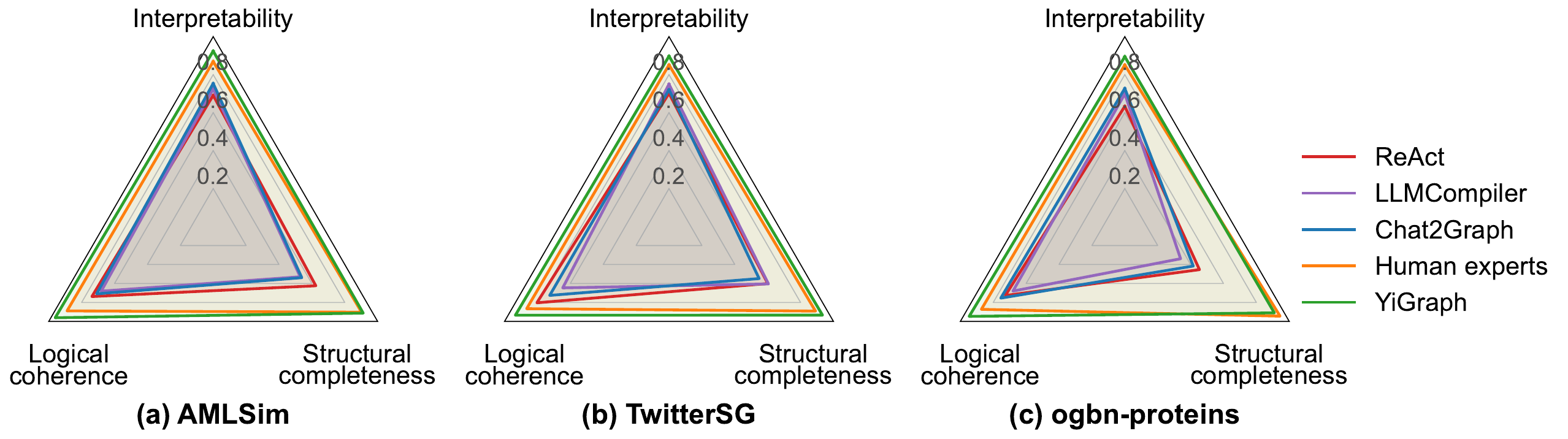}
     \vspace{-0.20in}
    \caption{\rev{Report quality of \system and baselines under  DeepSeek-V3.}}
    \label{fig:sec7_intent_report_quality_deepseek_v3}
  \end{minipage}
  \vspace{-0.1in}
\end{figure*}

\Paragraph{Performance on Instruction-driven Analysis Problems}  Table \ref{tab:instruction_accuracy} shows the results of \system against GraphTeam (GT) and Chat2Graph (C2G) on all six instruction-driven problems under both GPT-4o-mini and DeepSeek-V3. 
\rev{GraphTeam achieves 77.33\%--99.33\% accuracy on the first five tasks but drops to 13.33\%/16.00\% on PageRank-like tasks, mainly due to misinterpreted task-specific parameters during code generation. Chat2Graph achieves 3.33\%--60.00\% accuracy because tasks beyond its graph query-oriented workflow rely on LLM-generated graph computation code, introducing substantial uncertainty. In contrast, \system uses algorithm-level knowledge and constrained algorithm calls for reliable parameter configuration and execution, achieving 97.00\%--99.67\% accuracy. To analyze these gains, we classify each failed query by its earliest failure stage: algorithm selection, parameter binding, algorithm execution, or result extraction. As shown in Figure~\ref{fig:instruction_error_rates_broken}, \system reduces parameter binding errors to 0.17\%/0.11\% under GPT/DeepSeek, compared with 15.22\%/16.17\% for GraphTeam and 28.33\%/15.56\% for Chat2Graph, while eliminating Chat2Graph's 60.67\%/33.39\% algorithm execution errors. Algorithm selection errors are also reduced to 0.78\%/0.39\%, compared with 1.33\%/1.89\% and 2.22\%/1.06\%, respectively. Result extraction errors are also reduced to 0.17\% under both backends. These results indicate that directly reusing these systems may lead to more execution errors, while \system reduces these errors through hierarchical knowledge-guided selection and schema-guided interaction.}

\Paragraph{Performance on Intent-driven Analysis Problems}
We compare \system with Chat2Graph and human experts on multi-stage intent-driven problems. GraphTeam is not considered in this setting because it only supports single-stage instruction-driven graph tasks. Figure~\ref{fig:sec8_intent_e2e}(a)-(b) show that \system achieves accuracy comparable to human experts across all three domains.
\rev{Dataset-stratified question-level bootstrap for 95\% confidence intervals and two-sided exact paired permutation tests for $p$-values further show no significant difference between \system and human experts under either GPT-4o-mini (95\% CI: [-7.11, 7.11], $p=1.000$) or DeepSeek-V3 (95\% CI: [-8.00, 7.56], $p=1.000$).}
\rev{In contrast, under GPT-4o-mini, ReAct and LLMCompiler achieve only 28.00\%--40.00\% and 8.00\%--20.00\% accuracy, respectively; under DeepSeek-V3, they achieve 28.00\%--52.00\% and 8.00\%--28.00\%, respectively. These results show that general agent orchestration is insufficient for reliable graph analytics.}
Chat2Graph also achieves low accuracy, especially on ogbn-proteins, with only 24.00\% under GPT-4o-mini and 20.00\% under DeepSeek-V3. This is because Chat2Graph is mainly designed for graph-query-oriented workflows. Although it extends Neo4j~\cite{Neo4j} with the Graph Data Science library, its algorithm coverage is limited; when tasks require unsupported graph algorithms or graph learning methods, it tends to rely on graph queries or direct code generation, leading to incorrect results.

To demonstrate the low engineering overhead of \system, we compare its end-to-end execution time with all baselines and human experts, covering the full pipeline from algorithm modeling and deployment to result analysis (Figure~\ref{fig:sec8_intent_e2e}(c)-(d)). 
\rev{Compared with ReAct, LLMCompiler, Chat2Graph, and human experts, \system reduces end-to-end runtime by 14.84\%-68.84\%, 21.73\%-61.84\%, 19.91\%-56.35\%, and 75.62\%-95.74\%, respectively. The higher overhead of ReAct stems from its step-by-step reasoning and execution, where errors in earlier steps enter subsequent observations and introduce more reasoning and execution steps. LLMCompiler incurs higher overhead because its task DAG specifies only whether tasks depend on each other, but not which upstream outputs map to downstream inputs or how they should be transformed, requiring the code agent to infer these mappings and often triggering execution errors and repeated replanning.}
Chat2Graph’s higher overhead stems from its “one-thinker–multiple-actor” architecture, requiring repeated planner–executor interactions after each analysis step. Human experts spend most of their time understanding problems, selecting algorithms, implementing, deploying, and debugging. \system automates this pipeline and efficiently executes the constructed algorithm DAG.

We further evaluate report quality (Figures~\ref{fig:sec7_intent_report_quality_gpt4o_mini} and~\ref{fig:sec7_intent_report_quality_deepseek_v3}). Across both LLM backends, \system achieves 89.00\%–96.00\% scores, comparable to human experts, and outperforms \rev{the other three baselines. In contrast,  ReAct and LLMCompiler also score lower across all three dimensions, with ReAct achieving only 63.00\% –70.00\% in interpretability and LLMCompiler only 60.00\%–68.00\% in logical coherence, showing the limitations of general agent orchestration for multi-stage graph analytics.} Chat2Graph attains only 41.00\%–55.00\% structural completeness, and its coherence and interpretability remain limited, reflecting its limitations in maintaining multi-stage analytical consistency. 

\vspace{-0.05in}
\subsection{The efficacy of Iterative Intent Matching }

A key design of \system is to map user queries to executable workflows through iterative intent matching over a hierarchically organized knowledge base. The core idea is to progressively refine intent by leveraging knowledge at different levels of abstraction. 
To evaluate this design, we compare \system with Flat KB, which removes hierarchical organization, and with Hier. Tool RAG/Hier. Doc. RAG, which retain YiGraph's task-category layer but replace the algorithm KG with Tool RAG or Documentation RAG using either Top-3 or all-candidate retrieval followed by LLM selection.
Since real-world datasets that explicitly map user intent to graph algorithms are unavailable, we follow Prograph~\cite{ProGraph_NeurIPS_2024} to construct the evaluation workload. Specifically, we collect real-world questions from five representative domains (social networks, transportation, recommendation systems, healthcare, and finance). 
\rev{After deduplication and validation, we obtain 256 annotated questions, each labeled with a ground-truth algorithm and its task category in the knowledge base. We report two exact-match metrics: task-level and algorithm-level accuracy, defined as the percentages of questions for which the selected category and algorithm match their respective ground truths.}

Table~\ref{tab:kb_eval} shows that hierarchical organization significantly improves both effectiveness and efficiency. 
\rev{Since \system and these hierarchical RAG variants share the same task-category layer, their task-level accuracy is identical. Compared with FlatKB, \system improves algorithm-selection accuracy by 24.22\%/24.61\% and reduces token usage by 5.85$\times$/5.75$\times$ under GPT-4o-mini/DeepSeek-V3. The hierarchical organization first narrows the search to a task-specific candidate set, reducing ambiguity and token consumption. Within the hierarchical organization, \system also outperforms the best Tool RAG (66.02\%/63.28\%) and Documentation RAG (68.36\%/71.48\%) under GPT-4o-mini/DeepSeek-V3. We also observe that retrieving all algorithms generally outperforms Top-3 retrieval, indicating that vector similarity alone is insufficient to distinguish functionally similar algorithms, while the algorithm KG captures semantic relations and functional distinctions for more reliable selection.}

\begin{table}[h]
\vspace{-0.05in}
\centering \footnotesize
\caption{\rev{Accuracy and total input token comparison among YiGraph, Flat KB, Hier. Tool RAG, and Hier. Doc. RAG.}}
\vspace{-0.1in} 
\setlength{\tabcolsep}{1pt}
\label{tab:kb_eval}
\label{tab:kb_eval}
\renewcommand{\arraystretch}{0.95}
\begin{tabular}{llrrr}
\toprule
\multirow{2}{*}{Base LLM}
& \multirow{2}{*}{Methods}
& \multicolumn{2}{c}{Accuracy}
& \multirow{2}{*}{\makecell{Total input\\tokens}} \\
\cmidrule(lr){3-4}
& & Task Level & Algorithm Level & \\
\midrule
\multirow{6}{*}{GPT-4o-mini}
& Flat KB
& -- & 58.98\% & 15,565,510 \\
& YiGraph
& 89.06\% & \textbf{83.20\%} & 2,662,777 \\
& Hier. Tool RAG (Top-3)
& 89.06\% & 56.64\% & \textbf{1,764,016} \\
& Hier. Tool RAG (Top-all)
& 89.06\% & 66.02\% & 2,767,339 \\
& Hier. Doc. RAG (Top-3)
& 89.06\% & 60.94\% & 2,550,759 \\
& Hier. Doc. RAG (Top-all)
& 89.06\% & 68.36\% & 4,547,149 \\
\midrule
\multirow{6}{*}{DeepSeek-V3}
& Flat KB
& -- & 62.89\% & 15,916,502 \\
& YiGraph
& 94.14\% & \textbf{87.50\%} & 2,767,627 \\
& Hier. Tool RAG (Top-3)
& 94.14\% & 57.42\% & \textbf{1,867,114} \\
& Hier. Tool RAG (Top-all)
& 94.14\% & 63.28\% & 2,978,895 \\
& Hier. Doc. RAG (Top-3)
& 94.14\% & 61.33\% & 2,398,962 \\
& Hier. Doc. RAG (Top-all)
& 94.14\% & 71.48\% & 4,651,890 \\
\bottomrule
\end{tabular}
\end{table}

\begin{table}[h]
\vspace{-0.1in}
\centering
\caption{\newrev{Accuracy comparison between YiGraph and its
MA-GTS-style KB variant on intent-driven workloads.}}
\vspace{-0.1in}
\label{tab:magts_kb_intent}
\small
\setlength{\tabcolsep}{2pt}
\begin{tabular*}{\columnwidth}{llccc}
\toprule
Base LLM & Method & AMLSim & TwitterSG & ogbn-proteins \\
\midrule
\multirow{2}{*}{GPT-4o-mini}
& MA-GTS-style KB & 40.00\% & 32.00\% & 36.00\% \\
& YiGraph                    & 84.00\% & 84.00\% & 80.00\% \\
\midrule
\multirow{2}{*}{DeepSeek-V3}
& MA-GTS-style KB & 36.00\% & 44.00\% & 32.00\% \\
& YiGraph                    & 84.00\% & 88.00\% & 76.00\% \\
\bottomrule
\end{tabular*}
\vspace{-0.15in}
\end{table}

\Paragraph{\newrev{Comparison with an MA-GTS-style Knowledge Base}} 
\newrev{To evaluate whether explicitly modeling inter-algorithm differences improves algorithm selection, we compare YiGraph with MA-GTS~\cite{MAGTS_arxiv_2025}, a baseline that uses a hierarchical knowledge base to organize candidate algorithms by problem type. MA-GTS provides the LLM with all candidate algorithms for a given problem type and relies on the LLM to distinguish and select among them based on their individual descriptions, including complexity, applicability conditions, and parameter settings. Since MA-GTS is designed for single-step graph problems and cannot directly execute YiGraph's multi-stage workloads, we construct \textit{MA-GTS-style KB} by replacing only the algorithm knowledge organization and selection mechanism while keeping the remaining framework unchanged. Table~\ref{tab:magts_kb_intent} shows that YiGraph outperforms this variant by an average of 46.67\% and 45.33\% in accuracy across the three datasets with GPT-4o-mini and DeepSeek-V3, respectively. Since YiGraph and the variant share the same candidate algorithms and execution framework, the gain mainly stems from YiGraph's explicit modeling of inter-algorithm differences and their use in refining algorithm selection.}

\begin{figure*}[t]
    \centering
    \begin{minipage}[t]{0.49\textwidth}
        \centering
        \includegraphics[width=\linewidth]{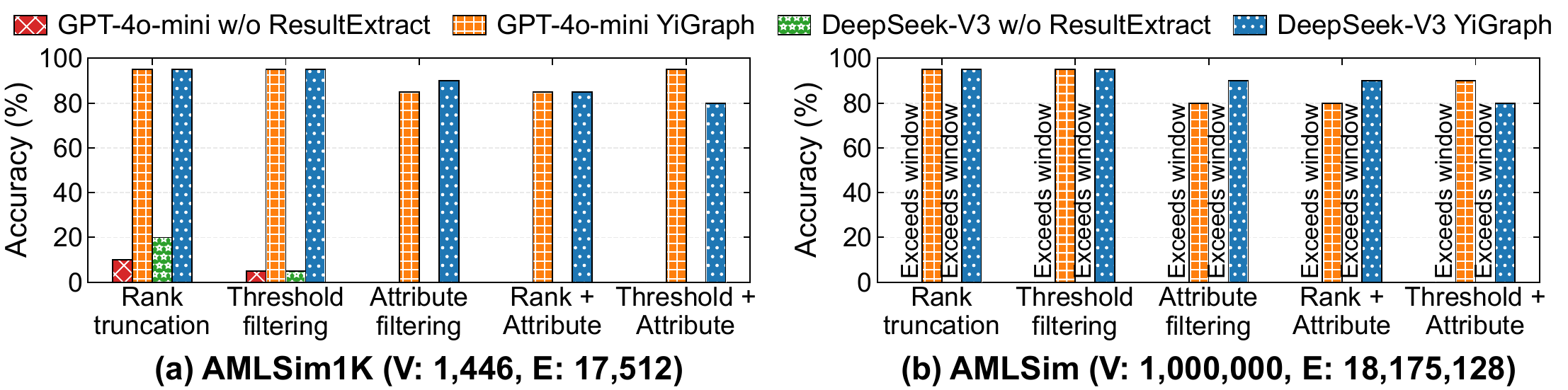}
         \vspace{-0.20in}
        \caption{Answer accuracy of \system and w/o ResultExtract across five filtering operations under two dataset sizes.}
        \label{fig:key_result_accuracy}
    \end{minipage}
    \hfill
    \begin{minipage}[t]{0.47\textwidth}
        \centering
        \includegraphics[width=\linewidth]{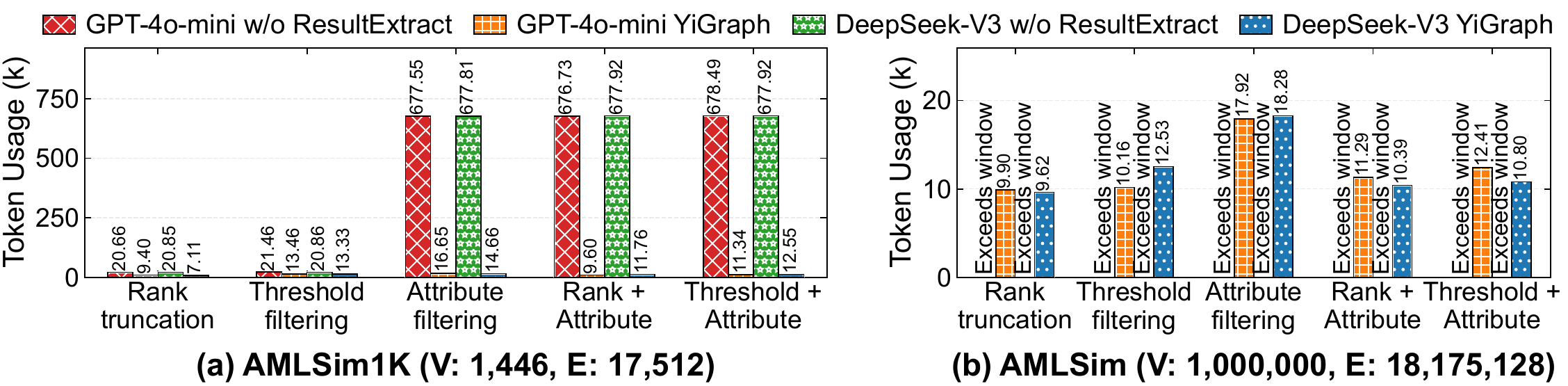}
         \vspace{-0.20in}
        \caption{Input token usage of \system and w/o ResultExtract across five filtering operations under two dataset sizes.}
        \label{fig:key_result_token}
    \end{minipage}
    \vspace{-0.10in}
\end{figure*}

\begin{figure}[t]
  \centering
  \begin{subfigure}[t]{0.48\linewidth}
    \centering
    \includegraphics[width=\linewidth]{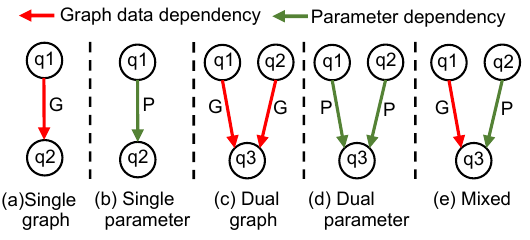}
    \caption{Dependency patterns.}
    \label{fig:sec8_dep_pattern}
  \end{subfigure}
  \hfill
  \begin{subfigure}[t]{0.48\linewidth}
    \centering
    \includegraphics[width=0.9\linewidth]{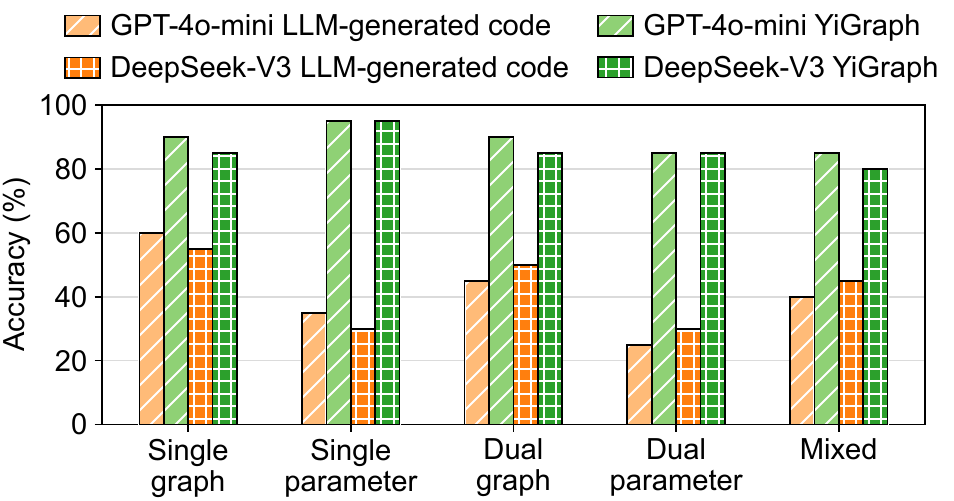}
    \caption{Performance results.}
    \label{fig:sec8_dep_result}
  \end{subfigure}
  \vspace{-0.10in}
  \caption{\rev{Accuracy comparison between LLM-generated adaptation code and \system's dependency management.}}
  \label{fig:sec8_dep_eval}
\end{figure}

\subsection{Semantic-aware Result Filter}
To evaluate the result filter module, we select five filtering operations: Rank truncation (top-$k$, maximum, minimum), Threshold filtering ($>x$, $<x$, above/below the average), Attribute filtering (node/edge attributes), Rank + Attribute, and Threshold + Attribute. We use GPT-5.4-mini to construct 20 questions per type, yielding 100 questions.
The baseline, \texttt{w/o ResultExtract}, feeds algorithm outputs directly to the LLM for filtering. To assess graph-size effects, we use AMLSim1K ($|V|=1{,}446$, $|E|=17{,}512$), sampled to permit direct LLM processing, and its full source graph, AMLSim1M ($|V|=1{,}000{,}000$, $|E|=18{,}175{,}128$). For each question, we manually implement the filtering code and execute it to obtain the corresponding ground-truth answer. We report answer accuracy and input token usage. An answer is correct only if it exactly matches the ground-truth answer, and accuracy is defined as the percentage of correctly answered questions. 
Figure~\ref{fig:key_result_accuracy} shows that \system outperforms \texttt{w/o ResultExtract}, achieving 85.00\%--95.00\% accuracy on both AMLSim1K and AMLSim1M. The baseline handles only a few simple tasks on AMLSim1K and exceeds the LLM context window on AMLSim1M, showing the limitations of direct LLM filtering for precise condition checking and multiple constraints. In contrast, \system applies exact filtering logic to structured results, maintaining stable accuracy across task types and graph sizes.
Figure~\ref{fig:key_result_token} shows that \system reduces token usage by about 2$\times$--50$\times$ on AMLSim1K and maintains similar usage on AMLSim1M. Executing generated filtering code over structured results keeps raw outputs outside the LLM context, whereas baseline token usage grows with output size and exceeds the context limit on large graphs. Overall, semantic-aware result filter improves both accuracy and efficiency across task types and graph sizes.

\begin{figure}[t]
    \centering
    \includegraphics[width=0.80\linewidth]{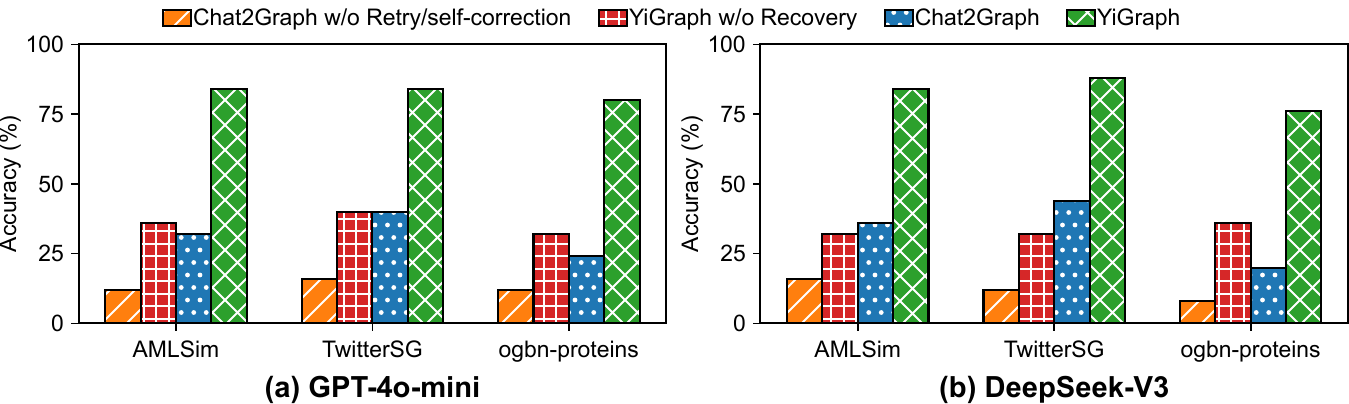}
    \vspace{-0.05in}
    \caption{\rev{Accuracy comparison of YiGraph and Chat2Graph with and without recovery.}}
    \label{fig:recovery_accuracy}
    \vspace{-0.15in}
\end{figure}

\begin{figure}[t]
    \centering
    \includegraphics[width=0.80\linewidth]{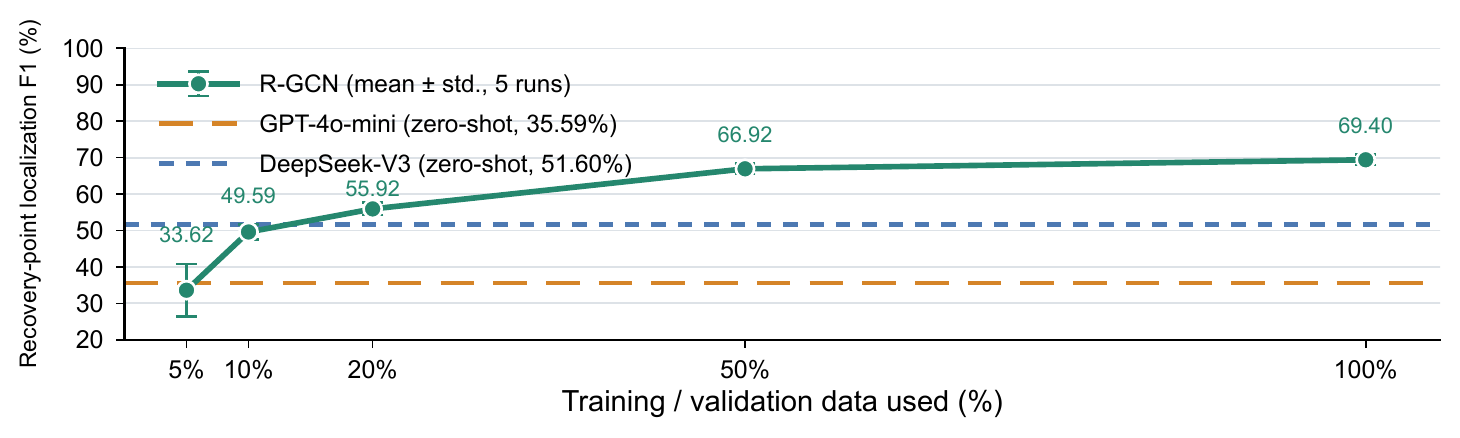}
    \vspace{-0.05in}
    \caption{\newrev{Recovery-point localization in low-data regimes.}}
    \label{fig:low_data}
    \vspace{-0.15in}
\end{figure}

\subsection{Dependency-Aware Data Transformation}
We construct 100 annotated multi-step task samples. Specifically, we use five representative dependency patterns that frequently arise in multi-step graph analysis workflows, covering dependencies on intermediate graphs, parameters, and their combinations, as shown in Figure~\ref{fig:sec7_dep_eval}(a). More complex dependencies in practical tasks can be derived from these basic patterns. We construct 20 samples for each pattern, and each sample is annotated with its dependency set. A prediction is counted as correct only when the predicted dependency set exactly matches the annotation. \rev{Accuracy is defined as the percentage of correctly predicted samples over all samples.}
\rev{
We further add an \textbf{LLM-generated code} baseline that takes upstream outputs, the downstream task, and its InputSpec to generate Python code for dependency identification and data transformation. As shown in Figure~\ref{fig:sec7_dep_eval}(b), \system achieves 80.00\%--95.00\% accuracy across dependency patterns, compared with 25.00\%--60.00\% for LLM-generated code. This shows that, without explicit connection rules, direct LLM inference of dependencies and transformations is error-prone, whereas \system's explicit dependency taxonomy and adaptation rules provide more reliable downstream execution.
}

\subsection{Dependency-Aware Error Recovery}
We conduct a dedicated evaluation of the recovery module on intent-driven graph analysis tasks. Specifically, we compare \system with a variant that disables recovery and directly propagates intermediate results to subsequent stages, denoted as \textbf{w/o Recovery}. 
\rev{We report the same exact-match answer accuracy as in the end-to-end evaluation of intent-driven problems.} 
\rev{As shown in Figure~\ref{fig:recovery_accuracy}, dependency-aware recovery increases the average accuracy from \textbf{34.67\%} to \textbf{82.67\%}. We set \texttt{retry\_count}=4, since increasing it to 6 improves accuracy by only 2.67\% while increasing execution time by 21.58\%. Under GPT-4o-mini and DeepSeek-V3, 44 and 47 of the 75 workflows initially encounter execution errors, of which 35 and 37 are successfully recovered, yielding an overall recovery rate of 79.12\%. To isolate the contribution of the non-recovery components, we disable recovery in both \system and Chat2Graph. \system still achieves 36.00\%/33.33\% accuracy under GPT-4o-mini/DeepSeek-V3, compared with 13.33\%/12.00\% for Chat2Graph without retry/self-correction. These results show that the non-recovery components provide substantial independent gains, while dependency-aware recovery further improves robustness and final accuracy.}

\begin{table}[t]
\centering \footnotesize
\caption{\rev{F1 scores of different methods for recovery-starting-point identification. LLM+R-GCN invokes R-GCN only when the LLM-reported trace-level confidence is below 0.8.}}
\vspace{-0.1in}
\label{tab:recovery_starting_point}
\renewcommand{\arraystretch}{0.95}
\begin{tabular}{lcc}
\toprule
\textbf{Method} & \textbf{LLM backend} & \textbf{F1} \\
\midrule
Failed-node retry              & --              & 23.64\% \\
Rule-based dependency tracking & --              & 29.03\% \\
Heuristic backtracking         & --              & 23.71\% \\
\midrule
LLM only                       & GPT-4o-mini     & 35.59\%  \\
LLM only                       & DeepSeek-V3     & 51.60\%  \\
Confidence-gated LLM+R-GCN     & GPT-4o-mini     & 38.21\%  \\
Confidence-gated LLM+R-GCN     & DeepSeek-V3     & 60.16\%  \\
R-GCN only                     & --              & \textbf{69.40\% } \\
\bottomrule 
\end{tabular}
\vspace{-0.15in} 
\end{table}

\begin{figure*}[t]
  \centering
  \vspace{-0.05in}
  \includegraphics[width=0.95\textwidth]{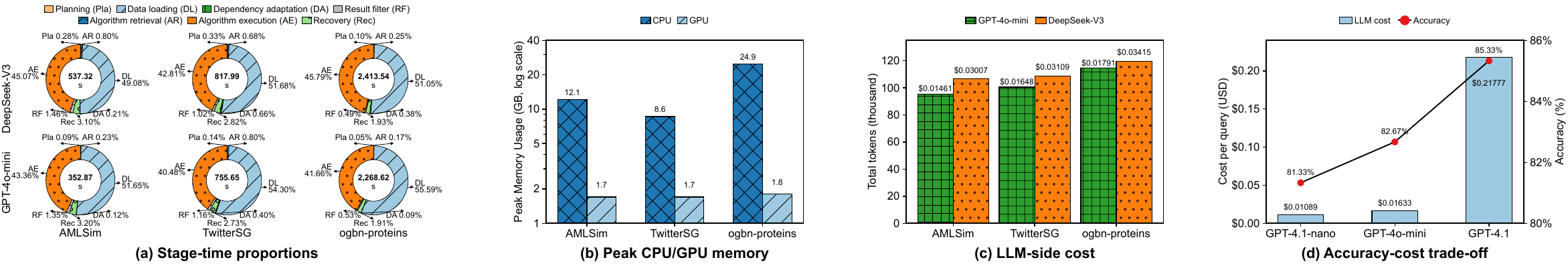}
  \vspace{-0.05in}
  \caption{\rev{Cost breakdown of \system across different datasets and LLM backends.}}
  \label{fig:yigraph_cost}
  \vspace{-0.15in}
\end{figure*}

\subsection{\rev{Recovery-Point Localization}}
\rev{
We compare R-GCN with failed-node retry, rule-based dependency tracking, heuristic backtracking, zero-shot LLM diagnosis, and LLM+R-GCN on the failed-workflow test split of our 1K-workflow fault-recovery dataset. The first three methods use the failed node, the earliest upstream node whose runtime input or output violates its InputSpec or OutputSpec, and hop-wise upstream backtracking to identify recovery starting points, respectively. For the LLM baselines, GPT-4o-mini and DeepSeek-V3 predict recovery starting points from workflow and execution information, while LLM+R-GCN invokes R-GCN when the LLM confidence falls below $\tau=0.8$.
As shown in Table~\ref{tab:recovery_starting_point}, R-GCN achieves the highest F1 score of 69.40\%. Failed-node retry, rule-based dependency tracking, and heuristic backtracking achieve 23.64\%, 29.03\%, and 23.71\%, respectively. GPT-4o-mini and DeepSeek-V3 achieve 35.59\% and 51.60\%, while their LLM+R-GCN variants further improve to 38.21\% and 60.16\%. These results show that explicitly modeling multi-hop error propagation over the task dependency graph provides more accurate recovery-point localization than heuristic or LLM-based alternatives.
}

\Paragraph{\newrev{Generalization in Low-Data Regimes}}
\newrev{To examine recovery-point localization with limited training data, we compare R-GCN with the two zero-shot LLM baselines as we reduce the training set from 100\% to 50\%, 20\%, 10\%, and 5\% of its original size, subsampling the validation set at the same proportions. At each fraction, we train R-GCN from scratch with fixed hyperparameters and select the checkpoint with the highest validation F1. Figure~\ref{fig:low_data} reports average F1 scores and standard deviations over five runs with different sampling and training seeds, evaluated on the same failed workflows in the fixed test split. With 5\% of the original training set (35 workflows), R-GCN achieves an F1 score of 33.62\%, below GPT-4o-mini (35.59\%) and DeepSeek-V3 (51.60\%). Increasing the training data to 10\% (70 workflows) raises its F1 score to 49.59\%, exceeding GPT-4o-mini but remaining below DeepSeek-V3. At 20\% (140 workflows), R-GCN reaches 55.92\%, outperforming both baselines. Its F1 score further increases to 66.92\% and 69.40\% at 50\% and 100\%, respectively. These results suggest that zero-shot LLM diagnosis is a useful alternative when training data are scarce, while R-GCN provides more accurate recovery-point localization as more training data become available.}

\subsection{\rev{Cost Analysis}}
\rev{
To evaluate the runtime and resource costs of \system, we profile its execution across three datasets and two LLM backends in terms of stage-wise runtime, peak CPU/GPU memory, token and monetary costs, and accuracy--cost trade-offs.
}
\rev{
Figures~\ref{fig:yigraph_cost}(a)--(c) report per-dataset averages, while Figure~~\ref{fig:yigraph_cost}(d) reports overall accuracy and average LLM cost per query. Data loading and algorithm execution dominate runtime, accounting for 94.15\%--97.25\% of end-to-end latency. Peak CPU/GPU memory is 8.6--24.9~GB/1.7--1.8~GB; GPU memory remains stable because Sentence-BERT and R-GCN operate on the execution DAG rather than graph data. GPT-4o-mini/DeepSeek-V3 consume 95K--114K/107K--120K tokens per query, costing \$0.01461--\$0.01791/\$0.03007--\$0.03415, with limited variation across graph scales due to semantic-aware result filtering. Figure~~\ref{fig:yigraph_cost}(d) shows that GPT-4.1-nano$\rightarrow$GPT-4o-mini increases cost by 1.50$\times$ for a 1.34-point accuracy gain, while GPT-4o-mini$\rightarrow$GPT-4.1 increases cost by 13.34$\times$ for only a 2.66-point gain. These diminishing returns reflect \system's structured workflow design, reducing reliance on unconstrained LLM reasoning. }
\section{Conclusion}
\label{conclusion}

We present \system, an autonomous agentic system that bridges high-level user intent and complex graph analytics through an algorithm-centric orchestration paradigm. \system translates user intent into executable multi-stage workflows of heterogeneous graph algorithms via hierarchical knowledge-guided planning. To ensure robust execution, it provides schema-guided algorithm invocation, task-aware result filtering, dependency-aware data adaptation, and topology-aware error recovery. Extensive evaluations on real-world intent-driven tasks show that \system achieves \rev{accuracy comparable to human experts} and higher accuracy than representative graph agents, while reducing end-to-end overhead. These results demonstrate that \system offers an effective and practical foundation for autonomous graph data analysis.

\Paragraph{\rev{Future Work}} \rev{ We plan to extend YiGraph in several directions. First, we will improve explainability and trustworthiness through transparent execution tracing and human-agent collaborative workflow validation. Second, we will develop a unified hybrid workflow framework that integrates graph algorithms with heterogeneous analytical operators through a unified execution interface. Third, inspired by database query optimization, we will investigate cost-aware DAG optimization to improve execution efficiency while preserving workflow semantics. Finally, we will explore human-in-the-loop orchestration by incorporating expert feedback into both workflow generation and dependency-aware recovery for continuous system improvement.}

\begin{acks}
This work was supported by the National Natural Science Foundation of China (U2241212, 62461146205, 62602108). Yanfeng Zhang and Qiange Wang are the corresponding authors.
\end{acks}


\bibliographystyle{ACM-Reference-Format}
\bibliography{sample}

\end{document}